\documentclass[nobalancelastpage,prl,twocolumn,aps,amsmath,amssymb,floatfix,10pt,longbibliography]{revtex4-2}
\usepackage{graphicx}
\usepackage{bm}
\usepackage{mathtools}
\usepackage{microtype}
\usepackage{xcolor}
\usepackage[colorlinks=true,allcolors=blue,pdfpagemode=UseNone,pdfpagelayout=OneColumn,pdfstartview=FitH]{hyperref}

\hypersetup{
  pdftitle={Reflection Gain and the Breakdown of the One-Dimensional Generalized Brillouin Zone},
  pdfauthor={Zeqi Xu, Jiangping Hu, Zhesen Yang}
}
\newcommand{\ii}{\mathrm{i}}
\newcommand{\ee}{\mathrm{e}}

\newcommand{\headcolor}{\color{red}}
\newcommand{\paperheading}[1]{\par\indent{\em\headcolor{}#1.}---\ignorespaces}
\newcommand{\appsec}[2]{\par\indent\pdfbookmark[2]{#2}{end.#1}\phantomsection{\em\headcolor{}#2.}---\ignorespaces\label{#1}}

\begin{document}
\raggedbottom
\widowpenalty=10000
\clubpenalty=10000
\renewcommand{\dbltopfraction}{0.85}
\renewcommand{\topfraction}{0.95}
\renewcommand{\bottomfraction}{0.75}
\renewcommand{\textfraction}{0.05}
\title{Reflection Gain and the Breakdown of the One-Dimensional Generalized Brillouin Zone}
\author{Zeqi Xu$^1$}
\author{Jiangping Hu$^{3,4}$}
\email[Corresponding author: ]{jphu@iphy.ac.cn}
\author{Zhesen Yang$^{1,2}$}
\email[Corresponding author: ]{yangzs@xmu.edu.cn}

\affiliation{$^1$Department of Physics, Xiamen University, Xiamen 361005, Fujian Province, China}
\affiliation{$^2$Asia Pacific Center for Theoretical Physics, Pohang 37673, Korea}
\affiliation{$^3$Beijing National Laboratory for Condensed Matter Physics and Institute of Physics, Chinese Academy of Sciences, Beijing 100190, China}
\affiliation{$^4$New Cornerstone Science Laboratory, Beijing, 100190, China}

\begin{abstract}
The generalized Brillouin zone (GBZ) describes non-Hermitian systems in one dimension (1D) but breaks down in 2D.
Here we derive an exact standing-wave rule for strips of any size and trace this breakdown to reflection gain: the ends can amplify the waves they reflect.
To leading order, the gain corrects the GBZ at finite size, giving accurate spectra and wavefunctions.
As a strip widens toward 2D, the gain brings in more bulk waves.
The rule adds them systematically and predicts a crossover length that can grow as the width squared.
Our theory lays a foundation for linking the 1D GBZ to 2D.
\end{abstract}
\maketitle

\begin{figure}[t]
\centering
\includegraphics[width=\columnwidth]{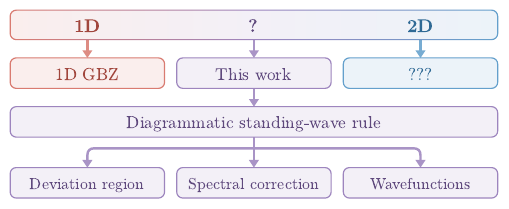}
\caption{\label{fig:overview}Scope of this work.
For strips between 1D and 2D, our standing-wave rule tells where the spectrum deviates from the 1D GBZ and gives the spectral corrections and wavefunctions.}
\end{figure}

\pdfbookmark[1]{Introduction}{sec:introNew}
\paperheading{Introduction}\label{sec:introNew}
Non-Hermitian systems can exhibit the non-Hermitian skin effect~\cite{Yao2018,Kunst2018,Okuma2020,MartinezAlvarez2018,Borgnia2020,Zhang2020,Song2019,Yi2020}, the accumulation of an extensive number of eigenstates at open boundaries~\cite{Bergholtz2021,Ding2022,ZhangX2022,Lin2023}.
In one dimension (1D), it can be described by non-Bloch band theory~\cite{Yao2018,Yokomizo2019,Yang2020,Lee2019,Kawabata2020,Xiong2024} in the thermodynamic limit through a simple generalized Brillouin zone (GBZ) condition, $|\beta_p|=|\beta_{p+1}|$.
In two dimensions (2D), by contrast, both the open-boundary-condition (OBC) spectrum and wavefunctions can depend on sample geometry, a phenomenon known as the geometry-dependent skin effect (GDSE)~\cite{ZhangK2022,Wang2023,Zhou2023,Wan2023,Zhang2023,Yi2025,Zhang2024}.
Consequently, the 1D GBZ condition fails in 2D, motivating recent efforts toward a 2D non-Bloch band theory~\cite{Zhang2024,Wang2024,Xing2026,Xu2024,Yokomizo2023,Hu2025,Zhang2025,Wang2025,Jiang2023}.
Yet a more basic question remains open~\cite{Xu2026}: how does the 1D GBZ condition break down as a system grows from 1D to 2D (Fig.~\ref{fig:overview})?

This question becomes concrete when we couple $W$ identical 1D chains of length $N$ side by side.
One chain is 1D, and two coupled chains are still 1D.
As $W$ increases, however, is a strip of $W$ chains 1D or 2D?
Clearly, the answer depends on $N$: for a fixed $W$, how large must $N$ be for the strip to lie in the 1D GBZ regime, and how does this depend on the geometry of the two ends?

\begin{figure*}[t]
\centering
\includegraphics[width=178mm]{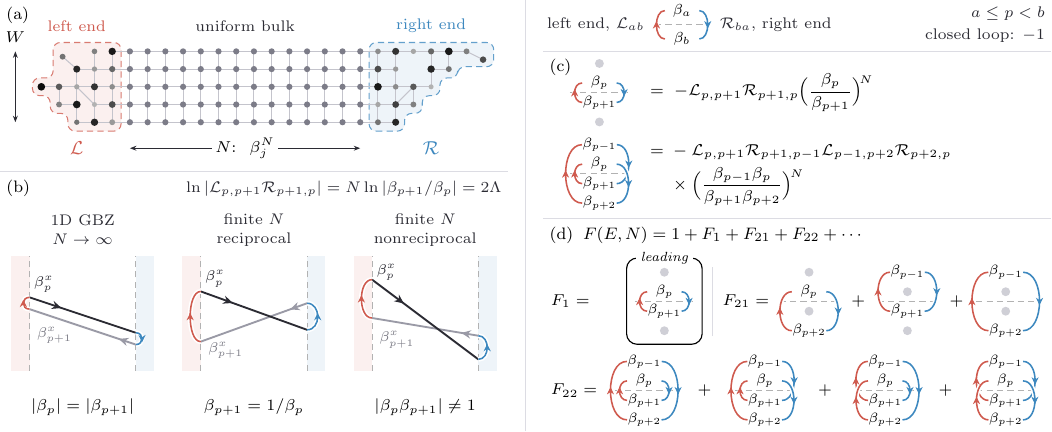}
\caption{\label{fig:picture}Standing waves between two effective ends.
(a) Uniform $N\times W$ bulk between two different ends.
(b) Amplitudes of $\beta_p^x$ (black) and $\beta_{p+1}^x$ (gray) on a logarithmic scale.
Red and blue arrows: reflection at the left and right ends.
(c) Loops that close after one (top) and two (bottom) round trips.
(d) All diagrams built from the middle four waves, grouped as in Eq.~\eqref{eq:fgen}.
Gray dots: waves that do not take part.}
\end{figure*}

In this Letter, we answer this question by deriving a diagrammatic standing-wave rule for strips with a uniform bulk and arbitrary ends [Fig.~\ref{fig:picture}(a)].
The 1D GBZ condition involves only the middle two bulk waves, $\beta_p$ and $\beta_{p+1}$ [Fig.~\ref{fig:picture}(b)].
As $W$ increases, standing waves in some energy regions can involve the middle four, from $\beta_{p-1}$ to $\beta_{p+2}$.
As $W$ increases further, they can involve the middle six, and so on.
Once we choose the middle waves to keep, our rule gives all their standing-wave contributions as closed-loop diagrams [Figs.~\ref{fig:picture}(c) and \ref{fig:picture}(d)].
Their sum determines the OBC spectrum and wavefunctions [Eq.~\eqref{eq:fgen}].
With all bulk waves kept, the rule is exact for arbitrary $N$ and $W$.

Even when two waves are enough, the 1D GBZ condition needs a correction at finite $N$.
Over one round trip, the two ends can provide a net reflection gain~\cite{Li2026} [Fig.~\ref{fig:picture}(b)].
To form a standing wave, bulk attenuation must balance this gain.
This requires $|\beta_p|<|\beta_{p+1}|$ instead of $|\beta_p|=|\beta_{p+1}|$.
The spectrum and wavefunctions then deviate from the 1D GBZ prediction.
We calculate both corrections explicitly from our standing-wave rule (Fig.~\ref{fig:overview}).
We find that, at fixed $W$, the spectrum approaches the thermodynamic limit as $1/N$.

The reflection gain, however, depends on $W$.
As $W$ increases, the corrections can grow until two waves are no longer enough.
To stay in the 1D GBZ regime, $N$ must therefore exceed a crossover length, which can grow roughly as $W^2$.
At fixed $N/W$, this length eventually outgrows $N$.
Counterintuitively, a small strip can thus lie in the 1D GBZ regime even though a larger strip of the same shape does not.
Unlike the critical skin effect of dissimilar chains~\cite{Li2020,Yokomizo2021,Qin2023}, this crossover occurs even when all chains are identical.
Whether this happens depends on the two ends, since they provide the gain.
Changing only their geometry can remove this crossover altogether.
Strip size and end geometry thus decide how the 1D GBZ condition breaks down on the way to 2D.

\pdfbookmark[1]{Standing waves between two effective ends}{sec:general}
\paperheading{Standing waves between two effective ends}\label{sec:general}
To understand this breakdown, we start from the familiar standing-wave picture behind the 1D GBZ condition~\cite{Yao2018,Yokomizo2019}.
The wave $\beta_p$ propagates to the right end, $\beta_{p+1}$ propagates back, and the two ends reflect one into the other.
This picture, however, leaves three questions open.
What are the two reflection amplitudes?
With more bulk waves, what are all the reflection channels and their amplitudes?
How do all these channels together determine the OBC spectrum and wavefunctions?
Starting from the boundary conditions at the two ends, we derive an exact standing-wave rule that answers all three questions.

To derive this rule, consider a uniform $N\times W$ bulk between two ends that may differ in geometry, hopping amplitudes, and on-site potentials [Fig.~\ref{fig:picture}(a)].
At energy $E$, the bulk equation $H(\beta)u=Eu$ has $p+q$ solutions $\beta_j$, each with a profile $u_j$ across the $W$ chains.
We order them by modulus, $|\beta_1|\leq\cdots\leq|\beta_{p+q}|$, and write the wavefunction as $\psi_x=\sum_{j=1}^{p+q}C_j\beta_j^xu_j$.
Substituting it into the $p$ boundary conditions at the left end and the $q$ at the right end gives $M_BC=0$, where $M_B$ is the boundary matrix~\cite{Alase2017} and $C$ contains the coefficients $C_j$.
A nonzero solution requires $\det M_B=0$.
This condition is exact and is the standard starting point of non-Bloch band theory~\cite{Yao2018,Yokomizo2019}.

We now expand this determinant.
Each term contains $q$ propagation factors $\beta_j^N$, one from each right boundary condition, and a coefficient that does not depend on $N$~\cite{Yuan2026}.
The product with the largest modulus is $(\beta_{p+1}\cdots\beta_{p+q})^N$, and we call its coefficient $A_0$.
Dividing $\det M_B$ by this whole term, we define
\begin{equation}\label{eq:fgen}
\begin{aligned}
F(E,N)&\equiv\frac{\det M_B}{A_0(\beta_{p+1}\cdots\beta_{p+q})^N}\\[4pt]
&=1+F_1+F_{21}+F_{22}+\cdots,\\[4pt]
F_1&=-\mathcal L_{p,p+1}\mathcal R_{p+1,p}
\left(\frac{\beta_p}{\beta_{p+1}}\right)^N.
\end{aligned}
\end{equation}
The zeros of $F(E,N)$ give the OBC spectrum.
The term $F_1$ comes from replacing $\beta_{p+1}$ by $\beta_p$ in the largest product.
Its coefficient, divided by $A_0$, is $-\mathcal L_{p,p+1}\mathcal R_{p+1,p}$.
The factor $\mathcal L$ comes from the left boundary conditions and $\mathcal R$ from the right ones, and we explain them below.

The other terms involve waves beyond the middle two.
Those built from the middle four waves, $\beta_{p-1}$ to $\beta_{p+2}$, form $F_{21}$ and $F_{22}$ [Fig.~\ref{fig:picture}(d)].
Each term in $F_{21}$ contains two of these waves, and each term in $F_{22}$ contains all four.
For example, the term in $F_{21}$ with $\beta_p$ and $\beta_{p+2}$ has the propagation factor
\begin{equation}\label{eq:extrafactor}
\left(\frac{\beta_p}{\beta_{p+2}}\right)^N
=\left(\frac{\beta_p}{\beta_{p+1}}\right)^N\left(\frac{\beta_{p+1}}{\beta_{p+2}}\right)^N.
\end{equation}
This is the factor of $F_1$ times an extra factor, $(\beta_{p+1}/\beta_{p+2})^N$.
Similarly, $F_{22}$ has the extra factor $(\beta_{p-1}/\beta_{p+2})^N$.
Since the waves are ordered by modulus, these extra factors are generally smaller than one in modulus and vanish as $N\to\infty$ at fixed $W$.
The same holds for all remaining terms.
In the thermodynamic limit, only $F_1$ can therefore balance the $1$ in Eq.~\eqref{eq:fgen}.
This gives the 1D GBZ condition, $|\beta_p|=|\beta_{p+1}|$, for any nonzero values of $\mathcal L_{p,p+1}$ and $\mathcal R_{p+1,p}$.

At finite $N$, however, these values matter.
Solving the boundary conditions at each end separately shows that they are the reflection amplitudes of the familiar picture [Fig.~\ref{fig:picture}(b)] (\hyperref[app:ends]{End Matter} and \hyperref[sm:start]{Supplemental Material}~\cite{SM}).
The right end reflects $\beta_p$ into $\beta_{p+1}$ with amplitude $\mathcal R_{p+1,p}$, and the left end reflects $\beta_{p+1}$ into $\beta_p$ with amplitude $\mathcal L_{p,p+1}$.
This answers the first question.
With the propagation factors $\beta_p^N$ to the right and $\beta_{p+1}^{-N}$ back to the left, $F_1$ describes one complete round trip.
The condition $1+F_1=0$ means that the wave returns to itself after this round trip and forms a standing wave.

All other terms describe the same process with more waves.
The right end can reflect any $\beta_a$ into any $\beta_b$, with amplitude $\mathcal R_{ba}$, and the left end can reflect any $\beta_b$ into any $\beta_a$, with amplitude $\mathcal L_{ab}$ ($a\leq p<b$).
This answers the second question.
With several waves, a loop can close after one round trip or several [Fig.~\ref{fig:picture}(c)], and separate loops can coexist.

These loops give our standing-wave rule for all terms in Eq.~\eqref{eq:fgen}.
Choose $n$ waves $\beta_a$ and $n$ waves $\beta_b$, and pair them one to one at each end in all possible ways.
Each red arrow gives $\mathcal L_{ab}$, and each blue arrow gives $\mathcal R_{ba}$.
Each chosen wave gives its propagation factor, $\beta_a^N$ or $\beta_b^{-N}$.
Each closed loop gives $-1$, as for closed orbits on quantum graphs~\cite{Band2012}.
The product of these factors is the contribution of the diagram.
In Fig.~\ref{fig:picture}(d), $n=1$ gives $F_1$ from the middle pair and $F_{21}$ from the other three pairs.
The four diagrams with $n=2$ give $F_{22}$.
The first and fourth contain two loops ($+$), and the second and third contain one ($-$).

Adding all diagrams answers the third question.
Together with the $1$, they give exactly $F(E,N)$, so the rule holds for any $N$ and $W$ (\hyperref[sm:subsec:diagrams]{Supplemental Material}).
At each eigenvalue, the same amplitudes also fix all $C_j$ and hence the wavefunction.
The larger $N$ is, the fewer waves we need.
Keeping only the middle two, four, or six thus gives successive approximations.

\pdfbookmark[1]{Leading-term approximation}{sec:leading}
\paperheading{Leading-term approximation}\label{sec:leading}
We first keep only the middle two waves, $\beta_p$ and $\beta_{p+1}$.
Equation~\eqref{eq:fgen} then reduces to $1+F_1=0$, or
\begin{equation}\label{eq:roundtripgen}
\mathcal L_{p,p+1}\mathcal R_{p+1,p}
\left(\frac{\beta_p}{\beta_{p+1}}\right)^N=1.
\end{equation}
We write $ \beta_j=\ee^{\ii k_j+\mu_j} $, where $ k_j $ is the phase advance per cell and $\mu_j=\ln|\beta_j|$ is the spatial growth rate of the $j$th wave.
The modulus of Eq.~\ref{eq:roundtripgen} shows how the 1D GBZ condition is corrected at finite $N$,
\begin{equation}\label{eq:intro}
\mu_{p+1}-\mu_p=\frac{2\Lambda(E,W)}{N}.
\end{equation}
With normalized $u_j$, the left end provides the gain $2\Lambda_{\rm L}\equiv\ln|\mathcal L_{p,p+1}|$, and the right end provides $2\Lambda_{\rm R}\equiv\ln|\mathcal R_{p+1,p}|$.
Their sum, $2\Lambda(E,W)\equiv2(\Lambda_{\rm L}+\Lambda_{\rm R})$, is the total reflection gain, independent of $N$.
Over one round trip, the ends amplify the wave by $\ee^{2\Lambda}$, and the bulk must attenuate it by the same factor [Fig.~\ref{fig:picture}(b)].
This gain was identified for two coupled chains in Ref.~\cite{Li2026}, and Eq.~\eqref{eq:intro} holds for any $W$ and arbitrary ends.
As $N\to\infty$ at fixed $W$, we recover $|\beta_p|=|\beta_{p+1}|$~\cite{Schmidt1960,Widom1974,Day1975,Boettcher2005}.

\begin{figure}[b!]
\centering
\includegraphics[width=\columnwidth]{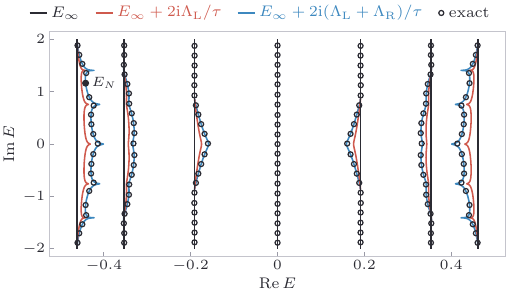}
\caption{\label{fig:gainstates}Spectrum of a rectangle [Eq.~\eqref{eq:stripmodel}, $W=7$, $N=300$].
1D GBZ spectrum (black), shifted by the gain of the left end (red) and of both ends [blue, Eq.~\eqref{eq:shift}].
Open circles: exact OBC eigenvalues (a selection).
Filled circle: eigenvalue $E_N$ of Fig.~\ref{fig:state}.}
\end{figure}

At finite $N$, the reflection gain corrects $\mu_p$ and $\mu_{p+1}$.
Since both waves belong to the same eigenvalue $E_N$, it corrects the energy as well.
As $N\to\infty$, $E_N$ approaches a point $E_\infty$ on the 1D GBZ spectrum, where the two waves have the same $k_p-k_{p+1}$ as at $E_N$ but equal moduli.
To leading order in $1/N$, Eq.~\eqref{eq:intro} then gives (\hyperref[sm:subsec:shift]{Supplemental Material})
\begin{equation}\label{eq:shift}
E_N-E_\infty\simeq\frac{2\ii\Lambda(E_\infty,W)}{\tau},\quad
\tau=N\left(\frac{1}{v_p^\infty}-\frac{1}{v_{p+1}^\infty}\right),
\end{equation}
where $v_j^\infty=\left.\ii\beta\partial E/\partial \beta\right|_{\beta=\beta_j}$ is the complex group velocity of the $j$th wave on the 1D GBZ, taken at $E_\infty$.
Here $\tau$ plays the role of the round-trip time, so $2\Lambda/\tau$ is the gain per unit time.
Since $\tau$ grows as $N$, the spectrum approaches the thermodynamic limit as $1/N$ at fixed $W$.
Everything in Eq.~\eqref{eq:shift} is known on the 1D GBZ spectrum, so we can predict the size and direction of the shift before computing the spectrum.
Solving Eq.~\eqref{eq:roundtripgen} self-consistently gives $E_N$ itself, and the same two waves give the wavefunction (\hyperref[app:twowaves]{End Matter}).

We now illustrate these results with one example (numerical details: \hyperref[sm:sec:modeltest]{Supplemental Material}).
We consider an $N\times W$ rectangle with open boundaries and the Hamiltonian
\begin{equation}\label{eq:stripmodel}
H(k_x,k_y)=2\ii\cos k_x+\tfrac12\cos(k_x+k_y).
\end{equation}
This is the reciprocal model of Ref.~\cite{Zhang2024} with different parameters, and it exhibits the GDSE.
Here $p=q=W$.

We start from the thermodynamic limit.
For $W=7$, the 1D GBZ spectrum consists of seven lines, each with a constant $\operatorname{Re}E$ [black lines in Fig.~\ref{fig:gainstates}].
At each point $E_\infty$ on these lines, we calculate the reflection amplitudes of the two ends (\hyperref[app:ends]{End Matter}) and add their gains one by one.
The left end moves $E_\infty$ to $E_\infty+2\ii\Lambda_{\rm L}/\tau$ (red lines).
The right end moves it further to $E_\infty+2\ii(\Lambda_{\rm L}+\Lambda_{\rm R})/\tau$ (blue lines), which is Eq.~\eqref{eq:shift}.
By inversion symmetry, the two ends provide the same gain, so each red line lies midway between the black and blue lines.
The visible shifts point toward the center and are largest on the two outermost lines, where the gain has sharp peaks.
The central line has no gain and does not move.

The exact results confirm this picture.
In Fig.~\ref{fig:gainstates}, the exact eigenvalues (open circles) lie on the blue lines, except at the sharp peaks, where Eq.~\eqref{eq:shift} overestimates the shift (\hyperref[sm:subsec:cases]{Supplemental Material}).
At the eigenvalue $E_N$ marked in Fig.~\ref{fig:gainstates}, the wavefunction agrees as well (\hyperref[app:twowaves]{End Matter}).

As $W$ increases, however, two waves are no longer enough.
Our rule remains accurate if we keep the middle four or more (\hyperref[app:fourwave]{End Matter}).
This raises a question: at what size does this crossover occur?
Figure~\ref{fig:gainstates} shows that the answer depends on energy.
Only part of the spectrum deviates from the 1D GBZ.
On each line, the eigenvalues in an interval around $\operatorname{Im}E=0$ leave the black line, while all others stay on it.
This interval is longest on the two outermost lines and vanishes on the central one (\hyperref[sm:subsec:cases]{Supplemental Material}).
We therefore ask at each energy $E_\infty$: how long must the strip be for two waves to be enough?

\begin{figure}[t]
\centering
\includegraphics[width=\columnwidth]{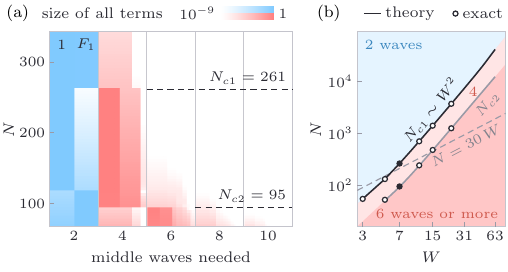}
\caption{\label{fig:crossoverlength}Crossover from two waves to many.
(a) Size of every term of $F(E_N,N)$, relative to the largest one, for $W=7$ and $E_\infty\simeq0.46$.
Blue: $1$ and $F_1$.
Red: all other terms, grouped by the number of middle waves they need and sorted by size.
(b) $N_{c1}$ (black) and $N_{c2}$ (gray) at the center of an outermost line (odd $W$): theory (lines) and exact spectra (circles; filled: $W=7$).
Dashed line: strips of the same shape.}
\end{figure}

\pdfbookmark[1]{Energy-dependent crossover lengths}{sec:subleading}
\paperheading{Energy-dependent crossover lengths}\label{sec:subleading}
To answer this question, we check which terms in Eq.~\eqref{eq:fgen} matter at a given length.
We choose a point $E_\infty$ on the 1D GBZ spectrum and follow its eigenvalue $E_N$ as $N$ decreases.
Figure~\ref{fig:crossoverlength}(a) shows the size of every term of $F(E_N,N)$ for $W=7$ and $E_\infty\simeq0.46$, the center of an outermost line.
For long strips, only $1$ and $F_1$ matter (blue), and all other terms are below $10^{-4}$.
At $N=261$, a term that needs the middle four waves jumps to order one (red), and two waves are no longer enough.
Near $N=95$, a term that needs the middle six waves follows.
We call these two lengths $N_{c1}(E_\infty)$ and $N_{c2}(E_\infty)$.
For $N>N_{c1}$, two waves are enough, and this part of the spectrum is in the 1D GBZ regime.
Between $N_{c2}$ and $N_{c1}$, we need four waves, and below $N_{c2}$, six or more.

For large $N$, the first two terms in Eq.~\eqref{eq:fgen} dominate.
How can the others come in as $N$ decreases?
By Eq.~\eqref{eq:extrafactor}, they carry extra factors such as $(\beta_{p+1}/\beta_{p+2})^N$, which stay small until two moduli become equal.
A new wave therefore enters when $|\beta_{p+1}|=|\beta_{p+2}|$ or $|\beta_{p-1}|=|\beta_p|$.
The gain makes this happen.
By Eq.~\eqref{eq:intro}, it splits the middle two waves by $\mu_{p+1}-\mu_p=2\Lambda/N$.
As $N$ decreases, this splitting grows until the middle two waves meet the next ones.
In general, $\beta_{p+2}$ and $\beta_{p-1}$ enter at different lengths, $N_{c1}^+$ and $N_{c1}^-$.
In a reciprocal strip such as ours, the waves form pairs $\beta$ and $1/\beta$, so the two enter together, at $N_{c1}$.

Equation~\eqref{eq:intro} also tells us the value of $N_{c1}$.
It relates every $N$ to its eigenvalue $E_N$.
At $N=N_{c1}$, $E_N$ reaches the energy $E_c$ where $|\beta_{p+1}|=|\beta_{p+2}|$.
Solving Eq.~\eqref{eq:intro} for $N$ at $E_c$ gives
\begin{equation}\label{eq:Nc}
N_{c1}(E_\infty)\simeq\frac{2\Lambda(E_c,W)}{\mu_{p+1}(E_c)-\mu_p(E_c)}.
\end{equation}
The next two waves enter at $N_{c2}$ in the same way (\hyperref[sm:subsec:firstcontact]{Supplemental Material}).

How do these lengths grow with $W$?
Figure~\ref{fig:crossoverlength}(b) shows them at the center of an outermost line, the line with the largest $N_{c1}$.
Both grow roughly as $W^2$, and Eq.~\eqref{eq:Nc} tells us why.
The denominator is approximately half the spacing between this line and the next one.
The lines lie at $\operatorname{Re}E=\tfrac12\cos[\pi j/(W+1)]$, like the levels in a box of width $W$, so this spacing shrinks as $1/W^2$.
The gain in the numerator changes much less.
The same law holds at other energies inside the interval of Fig.~\ref{fig:gainstates}, where the gain grows with $W$ (\hyperref[app:crossover]{End Matter}).

Two waves are enough only for $N>N_{c1}$, so what matters is $N/W^2$, not the aspect ratio $N/W$.
Strips of the same shape, $N=30W$ (dashed line), need two waves at $W=5$, four at $W=7$, and six at $W=15$.
A strip of fixed shape therefore leaves the 1D GBZ regime as it grows.
To stay in it, the strip needs $N\gg W^2$, not merely $N\gg W$.
Other end geometries change the gain and can even remove the crossover (\hyperref[sm:subsec:steps]{Supplemental Material}).

\pdfbookmark[1]{Summary and discussion}{sec:conclusion}
\paperheading{Summary and discussion}\label{sec:conclusion}
In summary, we have shown how the 1D GBZ breaks down as a strip grows from 1D to 2D.
The 1D GBZ keeps two bulk waves and ignores the ends.
The ends, however, can amplify the waves they reflect.
This gain shifts the spectrum, reshapes the wavefunctions, and finally brings in more waves.
One standing-wave rule describes all of this exactly.
These results have three broader implications.

First, one exact rule now connects 1D and 2D.
The 1D GBZ and the 2D theories~\cite{Zhang2024,Wang2024,Xing2026,Xu2024,Yokomizo2023,Hu2025,Zhang2025,Wang2025,Jiang2023} describe infinite systems.
Our rule covers every finite size in between.
It needs a uniform bulk with a finite hopping range.
The number of bands, the shape of the two ends, and disorder at the ends can be arbitrary (\hyperref[sm:subsec:ends]{Supplemental Material}).
It thus applies to strips of a large class of 2D lattices.

Second, we can now tell how long is long enough.
In numerical studies, a length of 50 or 100 sites may seem enough to represent the thermodynamic limit.
Whether this is true depends on the width.
The rectangle studied here must be much longer than a crossover length that grows roughly as $W^2$: about 130 sites for $W=5$, 1400 for $W=15$, and 41\,000 for $W=63$.
Even a strip a hundred times longer than wide can thus be far from this limit.

Third, our rule is also a numerical method for such long strips.
Direct diagonalization treats all sites at once, and a strong skin effect makes its rounding errors grow exponentially with length~\cite{Feng2025}.
With our rule, as in Ref.~\cite{Alase2017}, neither the cost nor the rounding error of an eigenvalue grows with $N$.
For direct diagonalization, $N=100$ is the first sampled length at which the maximum distance to the reference spectrum exceeds $10^{-2}$. Our rule stays accurate for the sampled levels up to $N=10^6$ (\hyperref[sm:sec:long]{Supplemental Material}).

In experiments, the two ends offer a direct test: keep the bulk of a sample and change only its ends.
For the clean rectangle, what matters is $N/W^2$.
With weak disorder of strength $V$ at both ends, the gain at a given energy stops growing with $W$, and what matters is $N/[W\ln(1/V)]$ (\hyperref[app:crossover]{End Matter}).
Disorder at the ends should therefore bring most of the spectrum back to the 1D GBZ regime.
In our model, 300 sites ($W=5$) are enough to see this (\hyperref[sm:subsec:steps]{Supplemental Material}).
Platforms where the GDSE has been observed~\cite{Wang2023,Zhou2023,Wan2023} are natural candidates.

An open question is which waves survive when length and width grow together.
Our rule stays exact all the way.
It thus gives a solid basis for linking the 1D GBZ to the 2D theories.

\let\originalbibfont\bibfont
\renewcommand{\bibfont}{\linespread{0.90}\originalbibfont}
\bibliographystyle{apsrev4-2}
\bibliography{reference}

\begingroup
\setlength{\abovedisplayskip}{8pt plus 2pt minus 2pt}
\setlength{\belowdisplayskip}{8pt plus 2pt minus 2pt}
\setlength{\belowdisplayshortskip}{8pt plus 2pt minus 2pt}
\setlength{\textfloatsep}{10pt plus 2pt minus 2pt}
\setlength{\floatsep}{10pt plus 2pt minus 2pt}
\section*{End Matter}
\appsec{app:ends}{How to compute the reflection amplitudes}
In this section, we calculate the reflection amplitudes from the boundary conditions.
As a concrete example, we consider the left end in Fig.~\ref{fig:leftend}(a).
The bulk consists of three chains, with the Hamiltonian of Eq.~\eqref{eq:stripmodel}.
At the left end, chain 3 has three extra sites, and chain 2 has one with an on-site potential $V$.
The hopping between the two extra sites at $x=0$ is $t'$.
Chain 1 has no extra site.
We denote the wavefunction on the four extra sites by $\phi_{\rm L}=(\phi_{0,2},\phi_{0,3},\phi_{-1,3},\phi_{-2,3})^T$.
We use $\psi_{x,y}$ for the bulk wavefunction and its extension to $x=0$.

We first write down all boundary conditions at this end,
\begin{equation}\label{eq:allbc}
\begin{aligned}
\phi_{0,1}&=0,\\
(E-V)\phi_{0,2}&=\ii\psi_{1,2}+\tfrac14\psi_{1,3}+t'\phi_{0,3},\\
E\phi_{0,3}&=\ii\psi_{1,3}+\ii\phi_{-1,3}+t'\phi_{0,2},\\
E\phi_{-1,3}&=\ii\phi_{0,3}+\ii\phi_{-2,3},\\
E\phi_{-2,3}&=\ii\phi_{-1,3}.
\end{aligned}
\end{equation}
The first one holds because chain 1 has no site at $x=0$.
The other four follow from the Schr\"odinger equation at the four extra sites.
The last two give $\phi_{-1,3}=\ii E\phi_{0,3}/(E^2+1)$, so the third one simplifies to
\begin{equation}\label{eq:threebc}
\varepsilon\phi_{0,3}=\ii\psi_{1,3}+t'\phi_{0,2},\qquad \varepsilon=E+\frac{E}{E^2+1}.
\end{equation}
Three conditions remain, one for each chain, and they contain the wavefunction only at $x=0$ and $x=1$.

\begin{figure}[t]
\centering
\includegraphics[width=\columnwidth]{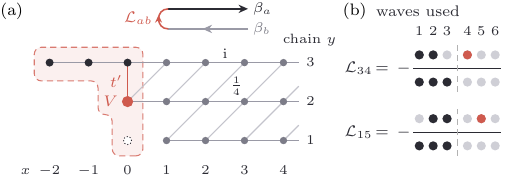}
\caption{\label{fig:leftend}Reflection amplitudes of an irregular left end.
(a) Three chains with the bulk of Eq.~\eqref{eq:stripmodel} (gray) and an irregular left end (dashed outline).
Black: extra sites of chain 3.
Red: extra site of chain 2 with an on-site potential $V$, and the hopping $t'$.
Dotted circle: missing site of chain 1.
(b) Waves in the two determinants of $\mathcal L_{34}$ and $\mathcal L_{15}$ (black).
Red: the arriving wave, which takes the place of the reflected one.}
\end{figure}

Matching the bulk and boundary equations at $x=1$ gives $\psi_{0,y}=\phi_{0,y}$ for $y=1,2,3$.
We now insert the bulk waves.
For three chains, the wavefunction is a sum of six of them,
\begin{equation}\label{eq:sixwaves}
\psi_{x,y}=\sum_{j=1}^{6}C_j\beta_j^xu_{jy},\qquad u_{jy}=\beta_j^{-y}\sin(y\theta_j),
\end{equation}
where $E=\ii(\beta_j+\beta_j^{-1})+\tfrac12\cos\theta_j$ gives two waves for each $\theta_j=\pi/4$, $\pi/2$, and $3\pi/4$.
Thus $p=q=3$.
The $j$th wave equals $u_{jy}$ at $x=0$ and $\beta_ju_{jy}$ at $x=1$.
The three conditions therefore become $\sum_jC_j\ell_j=0$, where each wave contributes one column,
\begin{equation}\label{eq:column}
\ell_j=\begin{pmatrix}
u_{j1}\\[2pt]
(E-V)u_{j2}-t'u_{j3}-\beta_j(\ii u_{j2}+\tfrac14u_{j3})\\[2pt]
\varepsilon u_{j3}-t'u_{j2}-\ii\beta_ju_{j3}
\end{pmatrix}.
\end{equation}
Each row is one boundary condition.
Without the extra sites, the end would be flat.
The wavefunction would then vanish at $x=0$ on all three chains, $\psi_{0,y}=0$, and the column would reduce to the profile of the wave,
\begin{equation}\label{eq:flatcolumn}
\ell_j=\begin{pmatrix}u_{j1}\\[1pt]u_{j2}\\[1pt]u_{j3}\end{pmatrix}
=\begin{pmatrix}\beta_j^{-1}\sin\theta_j\\[1pt]\beta_j^{-2}\sin2\theta_j\\[1pt]\beta_j^{-3}\sin3\theta_j\end{pmatrix}.
\end{equation}
These columns form the familiar boundary matrix of an open end~\cite{Yao2018,Yokomizo2019}.

The columns $\ell_j$ give all reflection amplitudes of the left end.
As we prove in the \hyperref[sm:subsec:diagrams]{Supplemental Material}, $\beta_4$ is reflected into $\beta_3$ with the amplitude
\begin{equation}\label{eq:L34}
\mathcal L_{34}=-\frac{\det(\ell_1,\ell_2,\ell_4)}{\det(\ell_1,\ell_2,\ell_3)}.
\end{equation}
The denominator contains the first $p$ waves.
In the numerator, the arriving wave $\beta_4$ takes the place of the reflected wave $\beta_3$ [Fig.~\ref{fig:leftend}(b)].
In the same way, $\ell_b$ takes the place of $\ell_a$ for any other $\mathcal L_{ab}$.
The right end follows the same rule, with the last $q$ waves and its own columns $r_j$,
\begin{equation}\label{eq:R43}
\mathcal R_{43}=-\frac{\det(r_3,r_5,r_6)}{\det(r_4,r_5,r_6)}.
\end{equation}
For a flat right end, $r_j=\beta_ju_j$.
The product of the two denominators, $\det(\ell_1,\ell_2,\ell_3)\det(r_4,r_5,r_6)$, is the coefficient $A_0$ in Eq.~\eqref{eq:fgen}.

With these amplitudes, the full expansion (\hyperref[sm:subsec:cases]{Supplemental Material}) gives all 94 exact eigenvalues for $V=1$, $t'=1/2$, a flat right end, and $N=30$ to within $10^{-13}$.
The irregular left end changes the gain strongly: at $E=0.3+0.5\ii$, it is $2\Lambda=1.2$, against $5.2$ for flat ends.

\begin{figure}[t]
\centering
\includegraphics[width=\columnwidth]{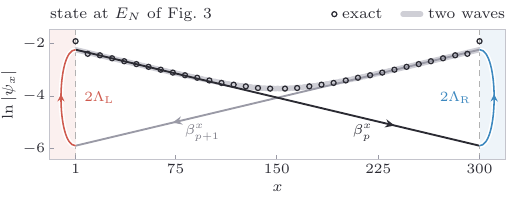}
\caption{\label{fig:state}State at the eigenvalue $E_N$ marked in Fig.~\ref{fig:gainstates}: exact (open circles), the two waves alone (black and gray lines), and their sum [Eq.~\eqref{eq:wavegen}, gray band], with $|\psi_x|^2=\sum_{y}|\psi_{x,y}|^2$.}
\end{figure}

\appsec{app:twowaves}{Eigenvalue and wavefunction from two waves}
Once the amplitudes are known, Eq.~\eqref{eq:roundtripgen} gives the eigenvalue $E_N$.
The equation is nonlinear in $E$, because the waves and the reflection amplitudes depend on $E$, so we solve it self-consistently.
Starting from a trial energy, such as $E_\infty$, we compute them, correct the energy as in Eq.~\eqref{eq:shift}, and repeat (\hyperref[sm:subsec:iteration]{Supplemental Material}).
For the rectangle of Fig.~\ref{fig:gainstates}, this reaches an exact eigenvalue to within $10^{-5}$ in at most six steps.

Only the product $\mathcal L_{p,p+1}\mathcal R_{p+1,p}$ enters Eq.~\eqref{eq:roundtripgen}.
The spectrum thus does not depend on how the gain is shared between the two ends.
The wavefunction, however, does.
Away from the ends, it is the sum of the same two waves (\hyperref[sm:subsec:leading]{Supplemental Material}),
\begin{equation}\label{eq:wavegen}
\begin{aligned}
\psi_x&\propto\mathcal L_{p,p+1}\,\beta_p^{x}u_p+\beta_{p+1}^{x}u_{p+1}\\[3pt]
&\propto\beta_p^{x-N}u_p+\mathcal R_{p+1,p}\,\beta_{p+1}^{x-N}u_{p+1}.
\end{aligned}
\end{equation}
The first form counts $x$ from the left end, where $\beta_{p+1}$ is reflected into $\beta_p$ with amplitude $\mathcal L_{p,p+1}$.
The second counts it from the right end, where $\beta_p$ is reflected into $\beta_{p+1}$ with amplitude $\mathcal R_{p+1,p}$.
By Eq.~\eqref{eq:roundtripgen}, the two forms describe the same wavefunction.
With normalized $u_j$, the two waves have equal amplitudes at $x/N=\Lambda_{\rm L}/\Lambda$, closer to the end with the smaller gain.
As $N$ grows, the spectral shift vanishes, but the relative amplitude of the two waves still changes by a factor of $\ee^{2\Lambda}$ across the strip, as in scale-free localization~\cite{Li2021,Guo2021,Li2023}.

Figure~\ref{fig:state} shows the state at one of the eigenvalues in Fig.~\ref{fig:gainstates}.
One wave decays to the right, the other decays to the left, and each end reflects one into the other.
Since both ends provide the same gain, the two waves cross in the middle, and the state accumulates at both ends.
Their sum (gray band) agrees with the exact state (open circles), except close to the ends, where other waves contribute.

\begin{figure}[t]
\centering
\includegraphics[width=\columnwidth]{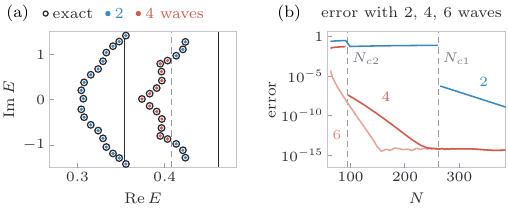}
\caption{\label{fig:subleading}Accuracy with two, four, and six waves ($W=7$).
(a) Exact eigenvalues (open circles) at $N=150$ near the outermost line and its neighbor (black lines).
Blue dots: given by two waves. Red dots: only by four.
Dashed line: $|\beta_{p+1}|=|\beta_{p+2}|$.
(b) Error for the eigenvalue of Fig.~\ref{fig:crossoverlength}(a).}
\end{figure}

\appsec{app:fourwave}{Keeping four or more waves}
We now keep more than two waves and show how this improves the spectrum of short strips.

With the middle four waves, the condition for an eigenvalue becomes
\begin{equation}\label{eq:fourwaves}
1+F_1+F_{21}+F_{22}=0,
\end{equation}
where $F_{21}$ and $F_{22}$ are the diagrams of Fig.~\ref{fig:picture}(d).
Similarly, the middle six waves add all diagrams with $\beta_{p-2}$ or $\beta_{p+3}$.

As an example, we shorten the rectangle of Fig.~\ref{fig:gainstates} to $N=150$.
At the center of the outermost line, this lies between $N_{c2}=95$ and $N_{c1}=261$.
Figure~\ref{fig:subleading}(a) shows the exact eigenvalues (open circles) near this line and its neighbor.
The gain moves them to the left.
On the dashed line, $|\beta_{p+1}|=|\beta_{p+2}|$.
The eigenvalues that have crossed it are missed by two waves, but four waves reproduce them (red dots).
All others need only two waves (blue dots).

Figure~\ref{fig:subleading}(b) shows the error for the eigenvalue of Fig.~\ref{fig:crossoverlength}(a), at the center of the outermost line.
For $N>N_{c1}$, two waves are enough, and the error decreases exponentially with $N$.
Below $N_{c1}$, it jumps to about 0.08, comparable to the line spacing.
With four waves, the error stays below $10^{-7}$ down to $N_{c2}$.
With six waves, it stays below $10^{-4}$ down to $N=63$.
Every two additional waves thus extend the rule to shorter strips.

\begin{figure}[t]
\centering
\includegraphics[width=\columnwidth]{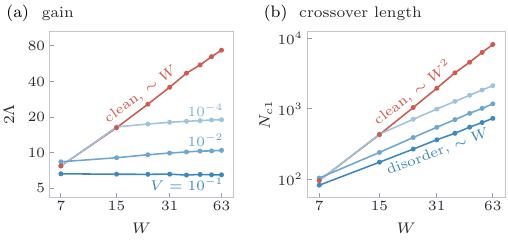}
\caption{\label{fig:crossover}Disorder at the two ends.
(a) Gain $2\Lambda(E_c,W)$ and (b) crossover length at $E_\infty\simeq0.35$, for clean ends (red) and for random potentials in $[-V,V]$ at both ends (blue, medians of 4000 realizations).}
\end{figure}

\appsec{app:crossover}{Disorder at the ends}
So far, the two ends of the rectangle were clean.
We now add disorder: random potentials, drawn uniformly from $[-V,V]$, on the first and last columns.
Related spectral sensitivity to two distant impurities has been studied on a cylinder~\cite{Shu2024}.

Figure~\ref{fig:crossover} compares the two cases at a given energy, $E_\infty\simeq0.35$, inside the interval of Fig.~\ref{fig:gainstates}.
With clean ends (red), the gain grows in proportion to $W$ [Fig.~\ref{fig:crossover}(a)], and $N_{c1}$ grows as $W^2$ [Fig.~\ref{fig:crossover}(b)].
With disorder (blue), the gain stops growing with $W$ and levels off at $2\ln(1/V)$ plus a constant of order one.
The crossover length then grows only in proportion to $W$ (\hyperref[sm:subsec:steps]{Supplemental Material}).
Numerically, we thus find
\begin{equation}\label{eq:saturation}
N_{c1}\sim
\begin{cases}
W^2 & \text{(clean)},\\[2pt]
W\ln(1/V) & \text{(disorder)}.
\end{cases}
\end{equation}
For $W=63$ and $V=0.1$, for example, $N_{c1}$ drops from about 8300 to 730.
On the outermost lines, however, it still grows roughly as $W^2$ (\hyperref[sm:subsec:steps]{Supplemental Material}).

We have found this scaling numerically in one model.
Whether it holds in general is an open question.

\clearpage
\endgroup
\onecolumngrid
\setcounter{section}{0}
\setcounter{subsection}{0}
\setcounter{equation}{0}
\setcounter{figure}{0}
\setcounter{table}{0}
\renewcommand{\thesection}{S\arabic{section}}
\renewcommand{\thesubsection}{\thesection.\Alph{subsection}}
\makeatletter
\renewcommand{\p@subsection}{}
\makeatother
\renewcommand{\theequation}{S\arabic{equation}}
\renewcommand{\thefigure}{S\arabic{figure}}
\renewcommand{\thetable}{S\arabic{table}}
\renewcommand{\theHequation}{S\arabic{equation}}
\renewcommand{\theHfigure}{S\arabic{figure}}
\renewcommand{\theHtable}{S\arabic{table}}

\setcounter{secnumdepth}{2}
\pdfbookmark[0]{Supplemental Material}{supplement}
\phantomsection\label{sm:start}
\begin{center}
\textbf{\large Supplemental Material}\\[4pt]
Reflection Gain and the Breakdown of the One-Dimensional Generalized Brillouin Zone
\end{center}

\noindent
This Supplemental Material derives the standing-wave rule from the boundary conditions (Sec.~\ref{sm:sec:boundary}) and shows how to construct the corresponding wavefunctions (Sec.~\ref{sm:sec:waves}).
Section~\ref{sm:sec:shift} relates reflection gain to the finite-size energy shift and the onset of the dimensional crossover.
We test these predictions on an analytically tractable strip model (Sec.~\ref{sm:sec:modeltest}) and compare the numerical stability of the standing-wave method and direct diagonalization in the presence of a strong skin effect (Sec.~\ref{sm:sec:long}).
Equation and figure numbers without the prefix S refer to the main text or the End Matter.

\section{Boundary conditions and diagrammatic expansion}
\label{sm:sec:boundary}

We construct the boundary matrix for a uniform strip with open ends (Sec.~\ref{sm:subsec:count}) and show how to modify its columns for arbitrary end geometries, hoppings, and on-site potentials (Sec.~\ref{sm:subsec:ends}).
We then expand the determinant in terms of reflection amplitudes and propagation factors to obtain the diagrammatic standing-wave rule (Sec.~\ref{sm:subsec:diagrams}).

\subsection{Boundary matrix for a uniform strip}
\label{sm:subsec:count}

We begin with the usual open boundary conditions (OBC) obtained by cutting a uniform chain at two positions between unit cells.
We retain the $N$ cells between the cuts, each containing $W$ sites, and remove all hoppings across either cut.
The resulting strip corresponds to the $N\times W$ bulk region in Fig.~\ref{fig:picture}(a) of the Letter.
How many independent conditions does each cut impose on the bulk waves?

Let $\psi_x$ denote the $W$-component wavefunction in cell $x$ and write $\Psi=(\psi_1^T,\ldots,\psi_N^T)^T$.
In the equation for cell $x$, the $W\times W$ hopping matrix $T_s$ multiplies $\psi_{x+s}$, with $s=-s_-,\ldots,s_+$.
Here $T_0$ describes the intracell couplings.
The term $T_{-s_-}\psi_{x-s_-}$ describes hopping from cell $x-s_-$ to cell $x$, whereas $T_{s_+}\psi_{x+s_+}$ describes hopping from cell $x+s_+$ to cell $x$.
Thus, the maximum hopping distances to the right and left are $s_-$ and $s_+$, respectively, and may differ.
We take $N>s_-+s_+$ so that the two sets of boundary rows are disjoint and at least one interior row remains.
We group the block rows of $H_{\rm bulk}\Psi=E\Psi$ according to which hoppings are cut,
\begin{equation}\label{sm:eq:bulkblocks}
 \setlength{\arraycolsep}{0.53pt}
 \renewcommand{\arraystretch}{1.58}
 \newcommand{\smT}[1]{\mathmakebox[2.42em]{T_{#1}}}
 \newcommand{\smD}{\smash{\ddots}}
 \newcommand{\smV}{\smash{\vdots}}
 \newcommand{\smColumn}{%
   \left[\begin{array}{@{}c@{}}
   \psi_1\\ \psi_2\\ \smV\\ \hline\noalign{\vskip-\arrayrulewidth}
   \psi_{1+s_-}\\ \smV\\ \psi_{N-s_+}\\ \hline\noalign{\vskip-\arrayrulewidth}
   \smV\\ \psi_{N-1}\\ \psi_N
   \end{array}\right]}
 \newcommand{\smBrace}{\renewcommand{\arraystretch}{1.36}\left.\vphantom{\begin{array}{c}\psi_1\\ \smV\\ \psi_N\end{array}}\right\}}
 \left[\begin{array}{@{}*{9}{c}@{}}
 \smT{0} & \smT{1} & \cdots & \smT{s_+} & & & & & \\
 \smT{-1} & \smT{0} & \smD & \smT{s_+-1} & \smT{s_+} & & & & \\
 \smV & \smD & \smD & \smD & \smD & \smD & & & \\
 \hline\noalign{\vskip-\arrayrulewidth}
 \smT{-s_-} & \smT{1-s_-} & \smD & \smT{0} & \smT{1} & \smD & \smT{s_+} & & \\
 & \smD & \smD & \smD & \smD & \smD & \smD & \smD & \\
 & & \smT{-s_-} & \smD & \smT{-1} & \smT{0} & \smD & \smT{s_+-1} & \smT{s_+}\\
 \hline\noalign{\vskip-\arrayrulewidth}
 & & & \smD & \smD & \smD & \smD & \smD & \smV\\
 & & & & \smT{-s_-} & \smT{1-s_-} & \smD & \smT{0} & \smT{1}\\
 & & & & & \smT{-s_-} & \cdots & \smT{-1} & \smT{0}
 \end{array}\right]
 \smColumn
 = E\smColumn
 \begin{array}{@{}l@{}}
 \smBrace\ s_-\ \text{rows}\\\noalign{\vskip7.5pt}
 \smBrace\ N{-}s_-{-}s_+\ \text{rows}\\\noalign{\vskip7.5pt}
 \smBrace\ s_+\ \text{rows} .
 \end{array}
\end{equation}
Blank entries denote zero blocks.
The middle $N-s_--s_+$ block rows contain the full range of hoppings and give the bulk equation
\begin{equation}\label{sm:eq:bulk}
 E\psi_x=\sum_{s=-s_-}^{s_+}T_s\psi_{x+s},
 \qquad s_-+1\le x\le N-s_+ .
\end{equation}
Substituting $\psi_x=\beta^x u$ with $\beta\ne0$ into Eq.~\eqref{sm:eq:bulk} and dividing by $\beta^x$ gives
\begin{equation}\label{sm:eq:bloch}
 E u=\sum_{s=-s_-}^{s_+}T_s\beta^s u=H(\beta)u .
\end{equation}
A nonzero solution $u$ requires the characteristic determinant to vanish.
Following Ref.~\cite{Alase2017}, we call an energy $E$ regular if $\det[EI_W-H(\beta)]$ is not identically zero as a function of $\beta$.
At a regular energy $E$, we write its Laurent expansion as
\begin{equation}\label{sm:eq:laurent}
 \det[E I_W-H(\beta)]=\sum_{j=-p}^{q}D_j(E)\beta^j,\qquad
 D_{-p}(E)D_q(E)\ne0 .
\end{equation}
Here $-p$ and $q$ are the lowest and highest powers of $\beta$, respectively.
Thus the characteristic equation has $p+q$ finite, nonzero roots, counted with multiplicity.
We consider distinct roots and order them by modulus, $|\beta_1|\le\cdots\le|\beta_{p+q}|$.
For each $\beta_j$, let $u_j$ solve Eq.~\eqref{sm:eq:bloch} and let $C_j$ denote the amplitude of the corresponding wave at the reference plane $x=0$.
The superposition
\begin{equation}\label{sm:eq:bulksum}
 \psi_x=\sum_{j=1}^{p+q}C_j\beta_j^x u_j
\end{equation}
satisfies the bulk equation for arbitrary coefficients $C_j$.

We now turn to the first $s_-$ and last $s_+$ block rows of Eq.~\eqref{sm:eq:bulkblocks}.
Since the hoppings across the two cuts are absent, these rows give the boundary equations
\begin{equation}\label{sm:eq:boundaryrows}
 \begin{aligned}
 E\psi_x&=\sum_{s=1-x}^{s_+}T_s\psi_{x+s},
 &1\le x\le s_- ,\\
 E\psi_x&=\sum_{s=-s_-}^{N-x}T_s\psi_{x+s},
 &N-s_++1\le x\le N .
 \end{aligned}
\end{equation}
To write all $N$ equations in the same form as the bulk equation, we introduce auxiliary wavefunction amplitudes on cells $1-s_-,\ldots,0$ and $N+1,\ldots,N+s_+$.
Comparing the extended bulk equation with Eq.~\eqref{sm:eq:boundaryrows}, we find that the contributions from the missing hoppings must sum to zero in each boundary row,
\begin{equation}\label{sm:eq:missing}
 \begin{aligned}
 \sum_{s=-s_-}^{-x}T_s\psi_{x+s}&=0,
 &1\le x\le s_-,\\
 \sum_{s=N+1-x}^{s_+}T_s\psi_{x+s}&=0,
 &N-s_++1\le x\le N .
 \end{aligned}
\end{equation}
Ordering the auxiliary amplitudes by increasing $x$ at each end gives two block triangular systems,
\begin{equation}\label{sm:eq:triangular}
 \begin{pmatrix}
 T_{-s_-}&T_{1-s_-}&\cdots&T_{-1}\\
 &T_{-s_-}&\ddots&\vdots\\
 &&\ddots&T_{1-s_-}\\
 &&&T_{-s_-}
 \end{pmatrix}
 \begin{pmatrix}\psi_{1-s_-}\\\psi_{2-s_-}\\\vdots\\\psi_0\end{pmatrix}=0,
 \qquad
 \begin{pmatrix}
 T_{s_+}&&&\\
 T_{s_+-1}&T_{s_+}&&\\
 \vdots&\ddots&\ddots&\\
 T_1&\cdots&T_{s_+-1}&T_{s_+}
 \end{pmatrix}
 \begin{pmatrix}\psi_{N+1}\\\psi_{N+2}\\\vdots\\\psi_{N+s_+}\end{pmatrix}=0 .
\end{equation}

We assume that any amplitudes confined to the ends can be eliminated~\cite{Alase2017} and that the remaining equations impose $p$ independent conditions on the $C_j$ at the left end and $q$ at the right end.
Below we verify this count for invertible outermost hopping matrices.
Collecting these $p+q$ conditions gives the boundary matrix equation
\begin{equation}\label{sm:eq:columns}
 M_B\mathbf C=0,
\end{equation}
where $\mathbf C=(C_1,\ldots,C_{p+q})^T$ and
\begin{equation}\label{sm:eq:boundarymatrix}
 M_B=\begin{pmatrix}
 \ell_1&\cdots&\ell_{p+q}\\[3pt]
 \beta_1^N r_1&\cdots&\beta_{p+q}^N r_{p+q}
 \end{pmatrix}.
\end{equation}
Here $\ell_j$ and $r_j$ are $p$- and $q$-component column vectors describing the contributions of the $j$th bulk wave to the left and right boundary conditions, respectively.
The factor $\beta_j^N$ accounts for propagation between the two reference planes.
At fixed energy, both $\ell_j$ and $r_j$ are independent of $N$.

A nontrivial solution requires $\det M_B=0$.
Expanding the determinant along its last $q$ rows, we find that each term contains a product of $q$ distinct propagation factors.
The two largest products in modulus differ by a factor of $(\beta_p/\beta_{p+1})^N$, as shown explicitly in Sec.~\ref{sm:subsec:diagrams}.
Provided that their coefficients remain finite and nonzero and the remaining terms are subleading, cancellation in the thermodynamic limit requires
\begin{equation}\label{sm:eq:gbz}
 |\beta_p|=|\beta_{p+1}|.
\end{equation}
This is the conventional one-dimensional GBZ condition~\cite{Yokomizo2019}.

The boundary conditions take a particularly simple form when both outermost hopping matrices are invertible,
\begin{equation}\label{sm:eq:fullrank}
 \det T_{-s_-}\ne0,\quad \det T_{s_+}\ne0 .
\end{equation}
Hence $p=Ws_-$ and $q=Ws_+$.
In this case, the two block triangular matrices in Eq.~\eqref{sm:eq:triangular} are invertible, and the boundary conditions reduce to
\begin{equation}\label{sm:eq:ghostzeros}
 \psi_{1-s_-}=\cdots=\psi_0=0,\qquad
 \psi_{N+1}=\cdots=\psi_{N+s_+}=0 .
\end{equation}
Substituting Eq.~\eqref{sm:eq:bulksum} into these conditions and factoring out $\beta_j^N$ at the right end, we obtain
\begin{equation}\label{sm:eq:cutcolumns}
 \ell_j=\begin{pmatrix}\beta_j^{1-s_-}u_j\\ \vdots\\ u_j\end{pmatrix},
 \qquad
 r_j=\begin{pmatrix}\beta_j u_j\\ \vdots\\ \beta_j^{s_+}u_j\end{pmatrix}.
\end{equation}
For nearest-neighbor hopping, $s_-=s_+=1$ and $p=q=W$, only the two auxiliary cells $x=0$ and $x=N+1$ remain, giving
\begin{equation}\label{sm:eq:nearest}
 \ell_j=u_j,\qquad r_j=\beta_j u_j ,
\end{equation}
as in Eq.~\eqref{eq:flatcolumn} for the flat left end and in the expression following Eq.~\eqref{eq:R43} for the flat right end in the End Matter.

\subsection{Boundary matrices for arbitrary ends}
\label{sm:subsec:ends}

We now consider the complete system shown in Fig.~\ref{fig:picture}(a) of the Letter.
We take the bulk to be the longest sequence of complete unit cells for which the hoppings both within the bulk and across the two cuts follow the bulk hopping rule in Eq.~\eqref{sm:eq:bulk}.
The remaining degrees of freedom on either side constitute the left and right ends, which may differ in geometry, hopping amplitudes, and on-site potentials~\cite{Alase2017}.

Removing all hoppings across the two cuts recovers the isolated bulk Hamiltonian in Eq.~\eqref{sm:eq:bulkblocks}.
Restoring these hoppings and denoting the wavefunctions in the two ends by $\phi_{\rm L}$ and $\phi_{\rm R}$, we obtain
\begin{equation}\label{sm:eq:obc}
 \underbrace{\begin{pmatrix}
 H_{\rm L}&V_{\rm LB}&0\\
 V_{\rm BL}&H_{\rm bulk}&V_{\rm BR}\\
 0&V_{\rm RB}&H_{\rm R}
 \end{pmatrix}}_{H_{\rm OBC}}
 \begin{pmatrix}\phi_{\rm L}\\ \Psi\\ \phi_{\rm R}\end{pmatrix}
 =E\begin{pmatrix}\phi_{\rm L}\\ \Psi\\ \phi_{\rm R}\end{pmatrix}.
\end{equation}
Here $H_{\rm L}$ and $H_{\rm R}$ are the Hamiltonians of the isolated ends.
The first subscript of each interface block specifies the receiving region.
For example, $V_{\rm LB}$ maps the bulk amplitudes to the left end, whereas $V_{\rm BL}$ acts in the opposite direction.
The zeros exclude direct coupling between the two ends.

Since the hoppings across the two cuts follow the bulk hopping rule, their maximum distances to the right and left remain $s_-$ and $s_+$, respectively.
Consider first the left cut.
A rightward hop from the left end into the bulk can reach only the first $s_-$ bulk cells.
Conversely, a leftward hop from the bulk into the left end can originate only from the first $s_+$ bulk cells.
Hence, only the first $s_-$ block rows of $V_{\rm BL}$ and the first $s_+$ block columns of $V_{\rm LB}$ can be nonzero.
Applying the same argument at the right cut, we obtain
\begin{equation}\label{sm:eq:couplingblocks}
 \begin{aligned}
 V_{\rm BL}^{\mathsf T}
 &=\left[\,*_{s_-}\;\big|\;0_{N-s_-}\,\right],
 &\qquad V_{\rm BR}^{\mathsf T}
 &=\left[\,0_{N-s_+}\;\big|\;*_{s_+}\,\right],\\[6pt]
 V_{\rm LB}
 &=\left[\,*_{s_+}\;\big|\;0_{N-s_+}\,\right],
 & V_{\rm RB}
 &=\left[\,0_{N-s_-}\;\big|\;*_{s_-}\,\right].
 \end{aligned}
\end{equation}
Here $*_n$ and $0_n$ denote a potentially nonzero submatrix and a zero submatrix, respectively, each containing $n$ block columns of width $W$.
Consequently, coupling the two ends to the bulk modifies only the first $s_-$ and last $s_+$ block rows of Eq.~\eqref{sm:eq:bulkblocks}.
These are precisely the boundary equations in Eq.~\eqref{sm:eq:boundaryrows}.
All $N-s_--s_+$ interior bulk equations remain unchanged.

To determine the modified boundary conditions, we write out the three block rows of Eq.~\eqref{sm:eq:obc},
\begin{equation}\label{sm:eq:blockrows}
 \begin{aligned}
 (E I-H_{\rm L})\phi_{\rm L}&=V_{\rm LB}\Psi,\\
 (E I-H_{\rm bulk})\Psi&=V_{\rm BL}\phi_{\rm L}+V_{\rm BR}\phi_{\rm R},\\
 (E I-H_{\rm R})\phi_{\rm R}&=V_{\rm RB}\Psi .
 \end{aligned}
\end{equation}
Whenever $E I-H_{\rm L}$ and $E I-H_{\rm R}$ are invertible, the first and last equations give
\begin{equation}\label{sm:eq:eliminate}
 \begin{aligned}
 \phi_{\rm L}&=(E I-H_{\rm L})^{-1}V_{\rm LB}\Psi,\\
 \phi_{\rm R}&=(E I-H_{\rm R})^{-1}V_{\rm RB}\Psi .
 \end{aligned}
\end{equation}
If either inverse does not exist, we retain the corresponding end amplitudes in Eq.~\eqref{sm:eq:blockrows} and solve the coupled equations directly.
When both inverses exist, substituting Eq.~\eqref{sm:eq:eliminate} into the second equation eliminates the end amplitudes and gives
\begin{equation}\label{sm:eq:effective}
 \begin{aligned}
 (E I-H_{\rm bulk})\Psi&=(\Sigma_{\rm L}+\Sigma_{\rm R})\Psi,\\
 \Sigma_{\rm L}&=V_{\rm BL}(E I-H_{\rm L})^{-1}V_{\rm LB},\\
 \Sigma_{\rm R}&=V_{\rm BR}(E I-H_{\rm R})^{-1}V_{\rm RB}.
 \end{aligned}
\end{equation}
The two self-energies $\Sigma_{\rm L}$ and $\Sigma_{\rm R}$ incorporate the effects of the entire left and right ends, respectively.
From the structures of the coupling matrices in Eq.~\eqref{sm:eq:couplingblocks}, the two self-energies take the form
\begin{equation}\label{sm:eq:selfenergyblocks}
 \Sigma_{\rm L}=
 \left[\begin{array}{c|c}
 \sigma_{\rm L}&0\\ \hline
 0&0
 \end{array}\right],
 \qquad
 \Sigma_{\rm R}=
 \left[\begin{array}{c|c}
 0&0\\ \hline
 0&\sigma_{\rm R}
 \end{array}\right],
\end{equation}
where $\sigma_{\rm L}$ and $\sigma_{\rm R}$ have dimensions $Ws_-\times Ws_+$ and $Ws_+\times Ws_-$, respectively.
At fixed energy, both submatrices remain unchanged as $N$ varies, provided that the ends and their interface couplings are held fixed.

We now return to the boundary equations in Sec.~\ref{sm:subsec:count}.
With the two ends attached, Eq.~\eqref{sm:eq:boundaryrows} becomes
\begin{equation}\label{sm:eq:coupledrows}
 \begin{aligned}
 E\psi_x
 &=\sum_{s=1-x}^{s_+}T_s\psi_{x+s}
 +\sum_{x'=1}^{s_+}(\Sigma_{\rm L})_{xx'}\psi_{x'},
 &&1\leq x\leq s_-,\\[6pt]
 E\psi_x
 &=\sum_{s=-s_-}^{N-x}T_s\psi_{x+s}
 +\sum_{x'=N+1-s_-}^{N}(\Sigma_{\rm R})_{xx'}\psi_{x'},
 &&N-s_++1\leq x\leq N.
 \end{aligned}
\end{equation}
As in Sec.~\ref{sm:subsec:count}, we introduce auxiliary amplitudes on cells $1-s_-,\ldots,0$ and $N+1,\ldots,N+s_+$ to represent the contributions from outside the bulk.
Comparing Eq.~\eqref{sm:eq:coupledrows} with the extended bulk equation gives
\begin{equation}\label{sm:eq:coupledmissing}
 \begin{aligned}
 \sum_{s=-s_-}^{-x}T_s\psi_{x+s}
 &=\sum_{x'=1}^{s_+}(\Sigma_{\rm L})_{xx'}\psi_{x'},
 &&1\leq x\leq s_-,\\[6pt]
 \sum_{s=N+1-x}^{s_+}T_s\psi_{x+s}
 &=\sum_{x'=N+1-s_-}^{N}(\Sigma_{\rm R})_{xx'}\psi_{x'},
 &&N-s_++1\leq x\leq N.
 \end{aligned}
\end{equation}
Ordering the auxiliary amplitudes by increasing $x$ at each end, as in Eq.~\eqref{sm:eq:triangular}, we obtain
\begin{equation}\label{sm:eq:coupledtriangular}
 \begin{pmatrix}
 T_{-s_-}&T_{1-s_-}&\cdots&T_{-1}\\
 &T_{-s_-}&\ddots&\vdots\\
 &&\ddots&T_{1-s_-}\\
 &&&T_{-s_-}
 \end{pmatrix}
 \begin{pmatrix}\psi_{1-s_-}\\\psi_{2-s_-}\\\vdots\\\psi_0\end{pmatrix}
 =\sigma_{\rm L}
 \begin{pmatrix}\psi_1\\\psi_2\\\vdots\\\psi_{s_+}\end{pmatrix},
 \begin{pmatrix}
 T_{s_+}&&&\\
 T_{s_+-1}&T_{s_+}&&\\
 \vdots&\ddots&\ddots&\\
 T_1&\cdots&T_{s_+-1}&T_{s_+}
 \end{pmatrix}
 \begin{pmatrix}\psi_{N+1}\\\psi_{N+2}\\\vdots\\\psi_{N+s_+}\end{pmatrix}
 =\sigma_{\rm R}
 \begin{pmatrix}\psi_{N+1-s_-}\\\psi_{N+2-s_-}\\\vdots\\\psi_N\end{pmatrix}.
\end{equation}
Comparing Eqs.~\eqref{sm:eq:triangular} and~\eqref{sm:eq:coupledtriangular}, we see that the two block triangular matrices remain unchanged.
Coupling the two ends to the bulk replaces the zero vectors on the right-hand sides of Eq.~\eqref{sm:eq:triangular} with the contributions from the respective end self-energies.

Since the interior bulk equation remains unchanged, the bulk roots $\beta_j$ and their internal vectors $u_j$ are the same as those of the isolated strip.
As in Sec.~\ref{sm:subsec:count}, we supplement the bulk-wave expansion in Eq.~\eqref{sm:eq:bulksum} with any additional solutions of the interior equations confined to the ends~\cite{Alase2017}.
We again assume that these amplitudes can be eliminated from Eqs.~\eqref{sm:eq:coupledrows}--\eqref{sm:eq:coupledtriangular}, leaving $p$ independent conditions at the left end and $q$ at the right end.
Together, these conditions give $M_B\mathbf C=0$, with
\begin{equation}\label{sm:eq:coupledmatrix}
 M_B=\begin{pmatrix}
 \ell_1&\cdots&\ell_{p+q}\\[3pt]
 \beta_1^N r_1&\cdots&\beta_{p+q}^N r_{p+q}
 \end{pmatrix}.
\end{equation}
The boundary matrix thus retains the form of Eq.~\eqref{sm:eq:boundarymatrix}, with the effects of the two ends incorporated into $\ell_j$ and $r_j$.
Since all cell coordinates entering the right boundary condition in Eq.~\eqref{sm:eq:coupledtriangular} differ from $N$ by fixed integers, the contribution of each bulk wave contains a common factor $\beta_j^N$.
At fixed energy, the entire length dependence of $M_B$ therefore resides in these propagation factors.

For invertible outermost hopping matrices [Eq.~\eqref{sm:eq:fullrank}], $p=Ws_-$ and $q=Ws_+$.
We group the amplitudes on either side of each cut and write the boundary conditions as
\begin{equation}\label{sm:eq:auxiliarymap}
 L_0\begin{pmatrix}\psi_{1-s_-}\\\vdots\\\psi_0\end{pmatrix}
 =L_1
 \begin{pmatrix}\psi_1\\\vdots\\\psi_{s_+}\end{pmatrix},
 \qquad
 R_1\begin{pmatrix}\psi_{N+1}\\\vdots\\\psi_{N+s_+}\end{pmatrix}
 =R_0
 \begin{pmatrix}\psi_{N+1-s_-}\\\vdots\\\psi_N\end{pmatrix}.
\end{equation}
In Eq.~\eqref{sm:eq:coupledtriangular}, $L_0$ and $R_1$ correspond to the block triangular matrices at the left and right ends, respectively.
The other two matrices are $L_1=\sigma_{\rm L}$ and $R_0=\sigma_{\rm R}$.
Keeping only the $j$th term in Eq.~\eqref{sm:eq:bulksum} gives
\begin{equation}\label{sm:eq:boundarywave}
 \psi_a=C_j\beta_j^a u_j,
 \qquad
 \psi_{N+a}=C_j\beta_j^N\beta_j^a u_j,
 \qquad 1-s_-\le a\le s_+ .
\end{equation}
We substitute Eq.~\eqref{sm:eq:boundarywave} into Eq.~\eqref{sm:eq:auxiliarymap} and move all terms to the left-hand side of each equation.
The coefficients of $C_j$ at the left end and $C_j\beta_j^N$ at the right end give the two boundary columns,
\begin{equation}\label{sm:eq:fullrankcolumns}
 \begin{aligned}
 \ell_j&=L_0
 \begin{pmatrix}\beta_j^{1-s_-}u_j\\ \vdots\\ u_j\end{pmatrix}
 -L_1
 \begin{pmatrix}\beta_j u_j\\ \vdots\\ \beta_j^{s_+}u_j\end{pmatrix},\\[10pt]
 r_j&=R_1
 \begin{pmatrix}\beta_j u_j\\ \vdots\\ \beta_j^{s_+}u_j\end{pmatrix}
 -R_0
 \begin{pmatrix}\beta_j^{1-s_-}u_j\\ \vdots\\ u_j\end{pmatrix}.
 \end{aligned}
\end{equation}
We obtain both columns without inverting $L_0$ or $R_1$.
Multiplying both sides of either boundary equation by the same invertible matrix leaves the allowed amplitudes $C_j$ unchanged.

For nearest-neighbor hopping, $s_-=s_+=1$ and $p=q=W$.
Equation~\eqref{sm:eq:auxiliarymap} reduces to
\begin{equation}\label{sm:eq:nearestmap}
 L_0\psi_0=L_1\psi_1,
 \qquad
 R_1\psi_{N+1}=R_0\psi_N .
\end{equation}
The four matrices are now $W\times W$, and Eq.~\eqref{sm:eq:fullrankcolumns} becomes
\begin{equation}\label{sm:eq:nearestcolumns}
 \ell_j=(L_0-\beta_j L_1)u_j,
 \qquad
 r_j=(\beta_j R_1-R_0)u_j .
\end{equation}
For clean, flat ends [Eq.~\eqref{sm:eq:ghostzeros}], setting $L_0=R_1=I_W$ and $L_1=R_0=0$ recovers Eq.~\eqref{sm:eq:nearest}.

\smallskip
\noindent\textit{Boundary impurities.}---The first and last cells now have intracell Hamiltonians $T_0+V_{\rm L}$ and $T_0+V_{\rm R}$, respectively, with diagonal on-site potentials $V_{\rm L}$ and $V_{\rm R}$.
Comparison with the extended bulk equation gives
\begin{equation}\label{sm:eq:impurityends}
 T_{-1}\psi_0=V_{\rm L}\psi_1,\qquad
 T_1\psi_{N+1}=V_{\rm R}\psi_N .
\end{equation}
Here $V_{\rm L}$ and $V_{\rm R}$ take the place of $\sigma_{\rm L}$ and $\sigma_{\rm R}$ in Eq.~\eqref{sm:eq:coupledtriangular}.
Comparing Eq.~\eqref{sm:eq:impurityends} with Eq.~\eqref{sm:eq:nearestmap} gives
\begin{equation}\label{sm:eq:impurityblocks}
 L_0=T_{-1},\quad L_1=V_{\rm L},\qquad
 R_1=T_1,\quad R_0=V_{\rm R}.
\end{equation}
Substituting Eq.~\eqref{sm:eq:impurityblocks} into Eq.~\eqref{sm:eq:nearestcolumns}, we obtain
\begin{equation}\label{sm:eq:disordercolumns}
 \ell_j=(T_{-1}-\beta_j V_{\rm L})u_j,\qquad
 r_j=(\beta_j T_1-V_{\rm R})u_j.
\end{equation}
For $V_{\rm L}=V_{\rm R}=0$, we obtain $\ell_j=T_{-1}u_j$ and $r_j=\beta_j T_1u_j$.
The common factors $T_{-1}$ and $T_1$ cancel in the reflection matrices [Eq.~\eqref{sm:eq:reflection}], giving the same result as for the clean ends in Eq.~\eqref{sm:eq:nearest}.

\subsection{Diagrammatic expansion of the boundary determinant}
\label{sm:subsec:diagrams}

We now show how the expansion of the boundary determinant $\det M_B$ leads to Eq.~\eqref{eq:fgen} of the Letter and the diagrammatic rule in Fig.~\ref{fig:picture}.
To separate boundary reflection from bulk propagation, we first rewrite the boundary matrix in Eq.~\eqref{sm:eq:coupledmatrix}.

We list the waves reflected at each end starting with the middle pair, $p$ on the left and $p+1$ on the right.
This reverses the first $p$ columns relative to Eq.~\eqref{sm:eq:coupledmatrix} and gives the two reference matrices
\begin{equation}\label{sm:eq:reference}
 \begin{aligned}
 B_{\rm L}&=[\ell_p,\ldots,\ell_1],\\
 B_{\rm R}&=[r_{p+1},\ldots,r_{p+q}].
 \end{aligned}
\end{equation}
Assuming that both matrices are invertible, we obtain the left and right reflection matrices
\begin{equation}\label{sm:eq:reflection}
 \begin{aligned}
 \mathcal L&=-B_{\rm L}^{-1}[\ell_{p+1},\ldots,\ell_{p+q}],\\
 \mathcal R&=-B_{\rm R}^{-1}[r_p,\ldots,r_1].
 \end{aligned}
\end{equation}
In $\mathcal L_{ab}$ and $\mathcal R_{ba}$, the root indices run in the order $a=p,\ldots,1$ and $b=p+1,\ldots,p+q$. 
Thus $\ell_a$ occupies column $p+1-a$ of $B_{\rm L}$, while $r_b$ occupies column $b-p$ of $B_{\rm R}$.
For a unit incident amplitude in wave $b$ at the left end, the reflected amplitudes solve a linear system with coefficient matrix $B_{\rm L}$ and right-hand side $-\ell_b$.
The same argument at the right end gives a system with $B_{\rm R}$ and $-r_a$.
Cramer's rule therefore gives
\begin{equation}\label{sm:eq:cramer}
 \mathcal L_{ab}=-\frac{\det B_{\rm L}[\ell_a\leftarrow\ell_b]}{\det B_{\rm L}},
 \qquad
 \mathcal R_{ba}=-\frac{\det B_{\rm R}[r_b\leftarrow r_a]}{\det B_{\rm R}} .
\end{equation}
In each numerator the incident column replaces the reflected column.
Reversing the left columns in both determinants multiplies them by the same sign.
Rescaling each $u_j$ by $c_j\ne0$ multiplies $\mathcal L_{ab}$ by $c_b/c_a$ and $\mathcal R_{ba}$ by $c_a/c_b$.
Their product is invariant. We use unit-norm $u_j$ when comparing the gains of the two ends separately.

The propagation matrices toward the right and left ends are
\begin{equation}\label{sm:eq:round}
 \begin{aligned}
 \Pi_{\rightarrow}&=\operatorname{diag}(\beta_p^N,\ldots,\beta_1^N),\\
 \Pi_{\leftarrow}&=\operatorname{diag}(\beta_{p+1}^{-N},\ldots,\beta_{p+q}^{-N}).
 \end{aligned}
\end{equation}
Let $S$ be the permutation matrix that reverses the first $p$ columns of $M_B$ while leaving the last $q$ columns unchanged.
Using the above definitions, we obtain
\begin{equation}\label{sm:eq:factor}
 M_B S=
 \begin{pmatrix}
 B_{\rm L}&0\\
 0&B_{\rm R}
 \end{pmatrix}
 \begin{pmatrix}
 I_p&-\mathcal L\Pi_{\leftarrow}\\
 -\mathcal R\Pi_{\rightarrow}&I_q
 \end{pmatrix}
 \begin{pmatrix}
 I_p&0\\
 0&\Pi_{\leftarrow}^{-1}
 \end{pmatrix}.
\end{equation}
In the expansion of $\det M_B$ along its last $q$ rows, choosing the last $q$ columns gives the propagation product $(\beta_{p+1}\cdots\beta_{p+q})^N$ of largest modulus.
Its coefficient is $A_0=\det S\,\det B_{\rm L}\det B_{\rm R}$, where $\det S=(-1)^{p(p-1)/2}$.

Finally, dividing $\det M_B$ by this nonzero term gives
\begin{equation}\label{sm:eq:normalized}
 \begin{aligned}
 F(E,N)
 &=\frac{\det M_B}
 {\det S\,\det B_{\rm L}\det B_{\rm R}\det(\Pi_{\leftarrow}^{-1})}\\[5pt]
 &=\begin{vmatrix}
 I_p&-\mathcal L\Pi_{\leftarrow}\\
 -\mathcal R\Pi_{\rightarrow}&I_q
 \end{vmatrix}\\[5pt]
 &=\det\!\left[I_p-\mathcal L\Pi_{\leftarrow}\mathcal R\Pi_{\rightarrow}\right].
 \end{aligned}
\end{equation}
The last line follows by taking the Schur complement of $I_q$.
The eigenvalue condition $\det M_B=0$ is thus equivalent to $F(E,N)=0$. The first line of Eq.~\eqref{sm:eq:normalized} is the normalization in Eq.~\eqref{eq:fgen} of the Letter.

We now expand the block determinant in the second line of Eq.~\eqref{sm:eq:normalized}.
Selecting all diagonal entries gives unity.
Since both diagonal blocks are identity matrices, every nontrivial permutation cycle in a nonzero term alternates between the two off-diagonal blocks.
Each selected off-diagonal entry takes the wave labeling its column into the wave labeling its row.
The entry $-\mathcal R_{ba}\beta_a^N$ describes propagation to the right in wave $a$ followed by reflection into $b$.
Likewise, $-\mathcal L_{ab}\beta_b^{-N}$ describes propagation to the left in wave $b$ followed by reflection into $a$.
Each nontrivial cycle thus involves the same number of waves in each direction.
The requirement that each row and column be selected exactly once ensures one-to-one reflection pairings at both ends.

Each such cycle represents a closed loop.
A loop containing $k$ round trips involves $2k$ off-diagonal entries, whose minus signs cancel.
The cycle itself contributes the permutation sign $(-1)^{2k-1}=-1$.
This gives one minus sign per closed loop, as prescribed by the diagrammatic rule in Fig.~\ref{fig:picture}(c).

Grouping the terms according to the participating bulk waves, we obtain
\begin{equation}\label{sm:eq:expansion}
 F(E,N)=1+F_1+F_{21}+F_{22}+\cdots .
\end{equation}

For the four middle roots in Fig.~\ref{fig:picture}(d), the two-wave contributions are
\begin{equation}\label{sm:eq:singleloops}
 \begin{aligned}
 F_1&=-\mathcal L_{p,p+1}\mathcal R_{p+1,p}
           \left(\frac{\beta_p}{\beta_{p+1}}\right)^N,\\[5pt]
 F_{21}&=-\mathcal L_{p-1,p+1}\mathcal R_{p+1,p-1}
           \left(\frac{\beta_{p-1}}{\beta_{p+1}}\right)^N\\
       &\quad-\mathcal L_{p,p+2}\mathcal R_{p+2,p}
           \left(\frac{\beta_p}{\beta_{p+2}}\right)^N\\
       &\quad-\mathcal L_{p-1,p+2}\mathcal R_{p+2,p-1}
           \left(\frac{\beta_{p-1}}{\beta_{p+2}}\right)^N .
 \end{aligned}
\end{equation}
Here $F_1$ comes from the middle pair, while $F_{21}$ collects the other three two-wave loops.
When all four waves participate, two pairings at each end give four diagrams with the same propagation factor.
Their sum is
\begin{equation}\label{sm:eq:doubleloops}
 F_{22}=
 \begin{vmatrix}
 \mathcal L_{p,p+1}&\mathcal L_{p,p+2}\\
 \mathcal L_{p-1,p+1}&\mathcal L_{p-1,p+2}
 \end{vmatrix}
 \begin{vmatrix}
 \mathcal R_{p+1,p}&\mathcal R_{p+1,p-1}\\
 \mathcal R_{p+2,p}&\mathcal R_{p+2,p-1}
 \end{vmatrix}
 \left(\frac{\beta_p\beta_{p-1}}{\beta_{p+1}\beta_{p+2}}\right)^N .
\end{equation}
Taking the diagonal products in both determinants or the off-diagonal products in both gives two separate loops and a plus sign.
The two mixed products each give a single loop and a minus sign.

The standing-wave equations at successive orders follow directly from the last line of Eq.~\eqref{sm:eq:normalized}.
With the ordering in Eqs.~\eqref{sm:eq:reflection} and~\eqref{sm:eq:round}, the first $r$ indices in each direction are $a=p,\ldots,p-r+1$ and $b=p+1,\ldots,p+r$.
To restrict propagation between the ends to these $2r$ waves, we retain only the first $r$ rows and columns of each matrix.
Denoting the resulting $r\times r$ blocks by the superscript $(r)$, we obtain
\begin{equation}\label{sm:eq:truncated}
 \det\!\left[
 I_r-\mathcal L^{(r)}\Pi_{\leftarrow}^{(r)}
 \mathcal R^{(r)}\Pi_{\rightarrow}^{(r)}
 \right]=0,
 \qquad 1\le r\le\min(p,q).
\end{equation}
We first calculate $\mathcal L$ and $\mathcal R$ from the complete boundary conditions and then take the indicated blocks before forming the product.

For $r=1$, Eq.~\eqref{sm:eq:truncated} reduces to the leading-term approximation $1+F_1=0$ in Eq.~\eqref{eq:roundtripgen} of the Letter.
For $r=2$, it includes the subleading contributions from all four middle waves and gives $1+F_1+F_{21}+F_{22}=0$, as in Eq.~\eqref{eq:fourwaves} of the End Matter.
For $r=3$, the additional diagrams contain $\beta_{p-2}$ or $\beta_{p+3}$ or both, with all participating waves drawn from the middle six.
Increasing $r$ systematically incorporates additional bulk waves and all their allowed standing-wave processes.

\section{Construction of finite-size wavefunctions}
\label{sm:sec:waves}

We first construct the exact wavefunction from the boundary equations (Sec.~\ref{sm:subsec:exact}).
We then match the solutions at the two ends using the two middle waves (Sec.~\ref{sm:subsec:leading}) and extend the matching to four or more waves (Sec.~\ref{sm:subsec:multi}).
At each order, we retain all waves reflected at either end when reconstructing the wavefunction.

\subsection{Exact wavefunctions}
\label{sm:subsec:exact}

In Sec.~\ref{sm:subsec:diagrams}, we determined the allowed energies by requiring the boundary determinant to vanish.
We now use the same boundary conditions to determine the relative amplitudes of the bulk waves.
For the $p+q$ distinct, finite, nonzero roots in Eq.~\eqref{sm:eq:bulksum}, the first $p$ and last $q$ rows of $M_B\mathbf C=0$ in Eq.~\eqref{sm:eq:coupledmatrix} give
\begin{equation}\label{sm:eq:splitbc}
 \begin{aligned}
 \sum_{j=1}^{p}\ell_j C_j
 &=-\sum_{j=p+1}^{p+q}\ell_j C_j,\\[4pt]
 \sum_{j=p+1}^{p+q}r_j C_j\beta_j^N
 &=-\sum_{j=1}^{p}r_j C_j\beta_j^N.
 \end{aligned}
\end{equation}
Writing the unknowns on the left in the order $p,\ldots,1$ in the first equation and $p+1,\ldots,p+q$ in the second gives the coefficient matrices $B_{\rm L}$ and $B_{\rm R}$ in Eq.~\eqref{sm:eq:reference}.
When both are invertible, Eq.~\eqref{sm:eq:reflection} gives the exact reflection relations
\begin{equation}\label{sm:eq:exactreflection}
 \begin{aligned}
 C_a&=\sum_{j=p+1}^{p+q}\mathcal L_{aj}C_j,
 &1\leq a\leq p,\\[4pt]
 C_b\beta_b^N&=\sum_{j=1}^{p}\mathcal R_{bj}C_j\beta_j^N,
 &p<b\leq p+q.
 \end{aligned}
\end{equation}
At the left end, each of the $q$ incident waves can contribute to all $p$ reflected waves.
At the right end, the $p$ incident waves can generate all $q$ reflected waves.
The factors $\beta_j^N$ in the second equation express both the incident and reflected amplitudes at the reference plane $x=N$.

At an eigenvalue for which $M_B$ has a one-dimensional null space, these equations fix all $C_j$ up to a common factor.
Referencing each reflected wave to the end where it is generated, we can write Eq.~\eqref{sm:eq:bulksum} as
\begin{equation}\label{sm:eq:fullwaves}
 \psi_x=\sum_{j=1}^{p+q}C_j\beta_j^x u_j
 =\sum_{a=1}^{p}C_a\beta_a^x u_a
 +\sum_{b=p+1}^{p+q}(C_b\beta_b^N)\beta_b^{x-N}u_b .
\end{equation}
If the boundary reduction in Secs.~\ref{sm:subsec:count} and~\ref{sm:subsec:ends} eliminated additional amplitudes confined to the ends, we recover them by back-substitution.
For a strip coupled to separate end regions, Eq.~\eqref{sm:eq:eliminate} then gives $\phi_{\rm L}$ and $\phi_{\rm R}$.
We normalize the entire state once all its components are known.

\subsection{Two-wave approximation}
\label{sm:subsec:leading}

In the two-wave (leading-term) approximation, we retain only waves $p$ and $p+1$ in the propagation between the two ends.
In the upper block row of $M_B$ in Eq.~\eqref{sm:eq:coupledmatrix}, we set $\ell_b$ to zero for $b>p+1$.
In the lower block row, we set $r_a$ to zero for $a<p$.
The boundary equations then become
\begin{equation}\label{sm:eq:tails}
 \begin{pmatrix}
 \ell_1&\cdots&\ell_{p-1}&\ell_p&\ell_{p+1}&0&\cdots&0\\[3pt]
 0&\cdots&0&r_p\beta_p^N&r_{p+1}\beta_{p+1}^N&
 r_{p+2}\beta_{p+2}^N&\cdots&r_{p+q}\beta_{p+q}^N
 \end{pmatrix}
 \mathbf C=0.
\end{equation}
Consider a wave $a<p$ reflected at the left end.
Equation~\eqref{sm:eq:tails} retains $\ell_a C_a$ at the left end and neglects $r_a C_a\beta_a^N$ at the right end.
Indeed, propagation across the strip multiplies the amplitude of wave $a$ relative to wave $p$ by $(\beta_a/\beta_p)^N$.
For a wave $b>p+1$ reflected at the right end, the corresponding factor relative to wave $p+1$ upon reaching the left end is $(\beta_{p+1}/\beta_b)^N$.
For fixed modulus ratios below unity, both factors are exponentially small in $N$.
This justifies the truncation when the relative reflection amplitudes do not compensate for this suppression.

All reflected waves remain in the equations at their respective ends, so $B_{\rm L}$ and $B_{\rm R}$ in Eq.~\eqref{sm:eq:reference} are unchanged.
The two incident waves, $p+1$ at the left and $p$ at the right, select the first columns of $\mathcal L$ and $\mathcal R$ in Eq.~\eqref{sm:eq:reflection}, giving
\begin{equation}\label{sm:eq:leadingreflection}
 \begin{aligned}
 C_a&=\mathcal L_{a,p+1}C_{p+1},
 &1\leq a\leq p,\\
 C_b\beta_b^N&=\mathcal R_{b,p}C_p\beta_p^N,
 &p<b\leq p+q.
 \end{aligned}
\end{equation}
These equalities hold for the truncated system in Eq.~\eqref{sm:eq:tails}. 
Adding the incident wave to all the waves reflected at each end gives the two local solutions
\begin{equation}\label{sm:eq:localwaves}
 \begin{aligned}
 \psi_x^{\rm L}
 &=C_{p+1}\left[\beta_{p+1}^x u_{p+1}
 +\sum_{a=1}^{p}\mathcal L_{a,p+1}\beta_a^x u_a\right],\\[4pt]
 \psi_x^{\rm R}
 &=C_p\left[\beta_p^x u_p
 +\beta_p^N\sum_{b=p+1}^{p+q}\mathcal R_{b,p}\beta_b^{x-N}u_b\right].
 \end{aligned}
\end{equation}
For the specified incident wave, each solution satisfies all the effective boundary conditions at its own end.
Both $\psi_x^{\rm L}$ and $\psi_x^{\rm R}$ describe the wavefunction inside the bulk strip. The amplitudes on any extra sites are $\phi_{\rm L}$ and $\phi_{\rm R}$ in Eq.~\eqref{sm:eq:blockrows}.

The two local solutions share the waves $\beta_p^x u_p$ and $\beta_{p+1}^x u_{p+1}$.
In the region where the other waves are negligible, matching the coefficients of these two waves fixes the relative amplitudes of the local solutions,
\begin{equation}\label{sm:eq:match}
 C_p=\mathcal L_{p,p+1}C_{p+1},
 \qquad
 C_{p+1}\beta_{p+1}^N=\mathcal R_{p+1,p}C_p\beta_p^N .
\end{equation}
Equating the two expressions for $C_p/C_{p+1}$ in Eq.~\eqref{sm:eq:match} gives
\begin{equation}\label{sm:eq:twowave}
 1-\mathcal L_{p,p+1}\mathcal R_{p+1,p}
 \left(\frac{\beta_p}{\beta_{p+1}}\right)^N=1+F_1=0.
\end{equation}
Conversely, at any solution of Eq.~\eqref{sm:eq:twowave}, choosing $C_{p+1}\ne 0$ and setting $C_p=\mathcal L_{p,p+1}C_{p+1}$ satisfies both equations in Eq.~\eqref{sm:eq:match}.
Thus local matching gives precisely the leading-term approximation to the boundary determinant, Eq.~\eqref{eq:roundtripgen} of the Letter.

The common part of the two local solutions is
\begin{equation}\label{sm:eq:common}
 \psi_x^{\rm M}=C_p\beta_p^x u_p+C_{p+1}\beta_{p+1}^x u_{p+1}.
\end{equation}
Each matching relation in Eq.~\eqref{sm:eq:match} expresses this common part relative to one end,
\begin{equation}\label{sm:eq:twoforms}
 \begin{aligned}
 \psi_x^{\rm M}
 &=C_{p+1}\left(\mathcal L_{p,p+1}\beta_p^x u_p+\beta_{p+1}^x u_{p+1}\right)\\
 &=C_p\beta_p^N\left(\beta_p^{x-N}u_p+
       \mathcal R_{p+1,p}\beta_{p+1}^{x-N}u_{p+1}\right).
 \end{aligned}
\end{equation}
Away from the ends, where the other waves are negligible, these are the two forms in Eq.~\eqref{eq:wavegen} of the End Matter.
At fixed bulk Hamiltonian, the two-wave eigenvalue equation depends on the ends only through the complex product $\mathcal L_{p,p+1}\mathcal R_{p+1,p}$.
The relative weight of the two waves depends on each reflection amplitude separately.

To see where their amplitudes are equal, we take $\|u_j\|=1$ and write $\mu_j=\ln|\beta_j|$, $2\Lambda_{\rm L}=\ln|\mathcal L_{p,p+1}|$, $2\Lambda_{\rm R}=\ln|\mathcal R_{p+1,p}|$, and $\Lambda=\Lambda_{\rm L}+\Lambda_{\rm R}$.
Taking the modulus of Eq.~\eqref{sm:eq:twowave} gives $N(\mu_{p+1}-\mu_p)=2\Lambda$, as in Eq.~\eqref{eq:intro} of the Letter.
The first line of Eq.~\eqref{sm:eq:twoforms} then gives
\begin{equation}\label{sm:eq:envelopes}
 \ln\frac{|C_p\beta_p^x|}{|C_{p+1}\beta_{p+1}^x|}
 =2\Lambda_{\rm L}-x(\mu_{p+1}-\mu_p)
 =2\Lambda_{\rm L}-2\Lambda\,\frac{x}{N}.
\end{equation}
For $\Lambda\ne0$, the two envelopes cross at $x/N=\Lambda_{\rm L}/\Lambda$ if this point lies inside the strip.
The amplitude ratio changes by a factor $\ee^{2\Lambda}$ from the right reference plane to the left one.
For $\Lambda=0$, the ratio is constant and equals unity only if both gains vanish.

The middle pair alone can miss appreciable contributions near the ends.
To restore the additional reflected waves, we add the two local solutions and subtract their common part once,
\begin{equation}\label{sm:eq:join}
 \begin{aligned}
 \psi_x&\simeq\psi_x^{\rm L}+\psi_x^{\rm R}-\psi_x^{\rm M}\\
 &=C_{p+1}\sum_{a=1}^{p}\mathcal L_{a,p+1}\beta_a^x u_a
 +C_p\beta_p^N\sum_{b=p+1}^{p+q}\mathcal R_{b,p}\beta_b^{x-N}u_b .
 \end{aligned}
\end{equation}
All $p+q$ waves can therefore enter the reconstructed state even though only two propagate between the ends in the standing-wave equation.
The residual at either boundary comes from the additional waves that reach it from the opposite end.

\subsection{Four-wave and higher-order approximations}
\label{sm:subsec:multi}

When $|\beta_{p-1}|$ approaches $|\beta_p|$ or $|\beta_{p+2}|$ approaches $|\beta_{p+1}|$, the corresponding wave can reach the opposite end with appreciable amplitude.
It can then affect the matching if the boundaries couple it to the middle pair.
To include all the standing-wave processes in Fig.~\ref{fig:picture}(d) of the Letter, we restore $\ell_{p+2}$ in the upper block row of Eq.~\eqref{sm:eq:tails} and $r_{p-1}\beta_{p-1}^N$ in the lower one.
With two incident waves at each end, the first two columns of $\mathcal L$ and $\mathcal R$ give
\begin{equation}\label{sm:eq:fourreflection}
 \begin{aligned}
 C_a&=\mathcal L_{a,p+1}C_{p+1}+\mathcal L_{a,p+2}C_{p+2},
 &1\leq a\leq p,\\
 C_b\beta_b^N&=\mathcal R_{b,p}C_p\beta_p^N
 +\mathcal R_{b,p-1}C_{p-1}\beta_{p-1}^N,
 &p<b\leq p+q.
 \end{aligned}
\end{equation}
The left solution now contains the waves with indices $1,\ldots,p+2$, and the right solution contains those with indices $p-1,\ldots,p+q$.
The two solutions must agree on the four coefficients they share.

Using the ordering of Eq.~\eqref{sm:eq:round} and the $2\times2$ blocks defined in Eq.~\eqref{sm:eq:truncated}, we write the four matching conditions as
\begin{equation}\label{sm:eq:fourmatch}
 \begin{aligned}
 \begin{pmatrix}C_p\\C_{p-1}\end{pmatrix}
 &=\mathcal L^{(2)}
 \begin{pmatrix}C_{p+1}\\C_{p+2}\end{pmatrix},\\[5pt]
 \begin{pmatrix}C_{p+1}\\C_{p+2}\end{pmatrix}
 &=\Pi_{\leftarrow}^{(2)}\mathcal R^{(2)}\Pi_{\rightarrow}^{(2)}
 \begin{pmatrix}C_p\\C_{p-1}\end{pmatrix}.
 \end{aligned}
\end{equation}
Substituting the second equation into the first gives
\begin{equation}\label{sm:eq:fournull}
 \left[I_2-\mathcal L^{(2)}\Pi_{\leftarrow}^{(2)}
 \mathcal R^{(2)}\Pi_{\rightarrow}^{(2)}\right]
 \begin{pmatrix}C_p\\C_{p-1}\end{pmatrix}=0.
\end{equation}
A nonzero solution requires the determinant in Eq.~\eqref{sm:eq:truncated} to vanish for $r=2$.
By Eqs.~\eqref{sm:eq:singleloops} and~\eqref{sm:eq:doubleloops}, this gives $1+F_1+F_{21}+F_{22}=0$, precisely Eq.~\eqref{eq:fourwaves} of the End Matter.
At a simple root of this equation, a null vector in Eq.~\eqref{sm:eq:fournull} fixes $C_p$ and $C_{p-1}$ up to a common factor.
The second line of Eq.~\eqref{sm:eq:fourmatch} then yields $C_{p+1}$ and $C_{p+2}$, and Eq.~\eqref{sm:eq:fourreflection} determines all remaining reflected amplitudes.

The four matched waves form the common part of the two local solutions. Adding the remaining waves reflected at each end gives
\begin{equation}\label{sm:eq:fourwaves}
 \psi_x^{\rm M}=\sum_{j=p-1}^{p+2}C_j\beta_j^x u_j,\qquad
 \psi_x^{\rm L}=\psi_x^{\rm M}+\sum_{a=1}^{p-2}C_a\beta_a^x u_a,\qquad
 \psi_x^{\rm R}=\psi_x^{\rm M}+\sum_{b=p+3}^{p+q}C_b\beta_b^x u_b .
\end{equation}
As in Eq.~\eqref{sm:eq:join}, we subtract $\psi_x^{\rm M}$ from $\psi_x^{\rm L}+\psi_x^{\rm R}$ to count each wave only once.

More generally, retaining $r$ incident waves at each end gives the three sums
\begin{equation}\label{sm:eq:multiwaves}
 \psi_x^{\rm L}=\sum_{j=1}^{p+r}C_j\beta_j^x u_j,\qquad
 \psi_x^{\rm M}=\sum_{j=p-r+1}^{p+r}C_j\beta_j^x u_j,\qquad
 \psi_x^{\rm R}=\sum_{j=p-r+1}^{p+q}C_j\beta_j^x u_j .
\end{equation}
Matching the $2r$ shared coefficients gives Eq.~\eqref{sm:eq:truncated}.
Increasing $r$ thus changes which waves participate in the matching while allowing all $p+q$ waves in the reconstruction at every order.
The two ends can also retain different numbers of incident waves.
Keeping all $q$ incident waves at the left end and all $p$ at the right recovers Eq.~\eqref{sm:eq:exactreflection} for arbitrary $p$ and $q$.

\section{Finite-size energy shift and dimensional crossover}
\label{sm:sec:shift}

We derive the leading energy shift from the one-dimensional generalized Brillouin zone (GBZ) spectrum at fixed relative phase (Sec.~\ref{sm:subsec:shift}).
We then impose the round-trip phase condition and solve iteratively for the discrete eigenenergies (Sec.~\ref{sm:subsec:iteration}).
Finally, we estimate the crossover length at which additional waves become important near a given GBZ energy (Sec.~\ref{sm:subsec:firstcontact}).

\subsection{Energy shift at fixed relative phase}
\label{sm:subsec:shift}

We begin with the round-trip condition for the two middle waves at energy $E_N$ [Eq.~\eqref{sm:eq:twowave}],
\begin{equation}\label{sm:eq:loopfactor}
 \mathcal L_{p,p+1}(E_N)\mathcal R_{p+1,p}(E_N)
 \left(\frac{\beta_p(E_N)}{\beta_{p+1}(E_N)}\right)^N=1 .
\end{equation}
As in the Letter, we write $\beta_j=\ee^{\ii k_j+\mu_j}$, where $k_j$ is the real phase advance per cell and $\mu_j=\ln|\beta_j|$ is the spatial growth rate.
The logarithm of the root ratio separates the relative phase from the difference in growth rates,
\[
 \Delta k(E)=\ii\ln\frac{\beta_{p+1}(E)}{\beta_p(E)}
 =k_p(E)-k_{p+1}(E)+\ii\bigl[\mu_{p+1}(E)-\mu_p(E)\bigr].
\]
Taking the modulus of Eq.~\eqref{sm:eq:loopfactor} gives
$\operatorname{Im}\Delta k(E_N)=2\Lambda(E_N,W)/N$ [Eq.~\eqref{eq:intro} of the Letter].
We choose a nearby point $E_\infty$ on the 1D GBZ spectrum at which the two waves have equal moduli and the same relative phase as at $E_N$.
On a continuous branch of the logarithm, we then have $\Delta k(E_\infty)=\operatorname{Re}\Delta k(E_N)$, so
\begin{equation}\label{sm:eq:fixedphase}
 \Delta k(E_N)-\Delta k(E_\infty)=\frac{2\ii\Lambda(E_N,W)}{N}.
\end{equation}

To determine the energy shift $\delta E_N=E_N-E_\infty$, we expand the left-hand side about $E_\infty$,
\begin{equation}\label{sm:eq:roundtime}
 \left.\frac{\partial\Delta k}{\partial E}\right|_{E_\infty}\delta E_N
+O(|\delta E_N|^2) =\frac{2\ii\Lambda(E_N,W)}{N}.
\end{equation}
It follows that $ \delta E_N=O(N^{-1}) $.
Expanding the right-hand side about $ E_\infty $ then gives
\begin{equation}
    \left.\frac{\partial\Delta k}{\partial E}\right|_{E_\infty}\delta E_N
+O(|\delta E_N|^2) =\frac{2\ii\Lambda(E_\infty,W)}{N}+O\left(\frac{|\delta E_N|}{N}\right)
\end{equation}
To first order, this reduces to
\begin{equation}
    E_N-E_\infty=\delta E_N=\frac{2\ii\Lambda(E_\infty,W)}      {N\left.\frac{\partial\Delta k}{\partial E}\right|_{E_\infty}}
\end{equation}
Expressing $ \left.\frac{\partial\Delta k}{\partial E}\right|_{E_\infty} $ in terms of the group velocities,
\begin{equation}
    \left.\frac{\partial\Delta k}{\partial E}\right|_{E_\infty}=        \ii\left(\left.\frac{\partial\ln\beta}{\partial E}\right|_{\beta=\beta_{p+1}(E_\infty)}
           -\left.\frac{\partial\ln\beta}{\partial E}\right|_{\beta=\beta_{p}(E_\infty)}\right)
 \equiv\frac{1}{v_p^{\infty}}-\frac{1}{v_{p+1}^{\infty}},
\end{equation}
we recover Eq.~\eqref{eq:shift} of the Letter,
\begin{equation}\label{sm:eq:gbzshift}
 E_N-E_\infty=\frac{2\ii\Lambda(E_\infty,W)}{\tau},\qquad
 \tau=N\left(\frac{1}{v_p^\infty}-\frac{1}{v_{p+1}^\infty}\right).
\end{equation}

\subsection{Iterative solution for the eigenenergy}
\label{sm:subsec:iteration}

As $E_\infty$ varies along the GBZ spectrum, Eq.~\eqref{sm:eq:gbzshift} traces a continuous curve.
To select discrete levels, we also impose the phase condition in Eq.~\eqref{sm:eq:loopfactor}.

\smallskip
\noindent\textit{Step 1. Locate the starting energies.}---For each trial energy $E$ on the GBZ, we solve for all roots $\beta_j$ and profiles $u_j$ and order the roots by modulus.
We form $B_{\rm L}$ and $B_{\rm R}$ [Eq.~\eqref{sm:eq:reference}] and solve Eq.~\eqref{sm:eq:reflection} with right-hand sides $-\ell_{p+1}$ and $-r_p$, respectively.
The first components give $\mathcal L_{p,p+1}$ and $\mathcal R_{p+1,p}$.
We choose $E_\infty^{(0)}$ on the GBZ so that the round-trip factor in Eq.~\eqref{sm:eq:loopfactor} is real and positive.

\smallskip
\noindent\textit{Step 2. Calculate the net gain and phase.}---The principal logarithm of the round-trip factor vanishes at a solution of Eq.~\eqref{sm:eq:loopfactor}.
Its imaginary part is the phase in $(-\pi,\pi]$ and its real part is the net gain,
\begin{equation}\label{sm:eq:logerror}
 \ln\!\left|\mathcal L_{p,p+1}\mathcal R_{p+1,p}
 \left(\frac{\beta_p}{\beta_{p+1}}\right)^N\right|
 =2\Lambda-N(\mu_{p+1}-\mu_p).
\end{equation}
At $E_\infty^{(0)}$, the phase vanishes by step~1 and $\mu_p=\mu_{p+1}$ on the GBZ.
The logarithm thus reduces to $2\Lambda(E_\infty^{(0)},W)$.

\smallskip
\noindent\textit{Step 3. Update the energy.}---At fixed reflection amplitudes, the logarithm has derivative $\ii N\,\partial\Delta k/\partial E=\ii\tau$, where $\tau=N(1/v_p-1/v_{p+1})$.
Setting its linear expansion to zero, first about $E_\infty^{(0)}$ and then about $E_N^{(1)}$, gives
\begin{equation}\label{sm:eq:update}
 \begin{aligned}
 E_N^{(1)}&=E_\infty^{(0)}
 +\frac{2\ii\Lambda(E_\infty^{(0)},W)}{\tau(E_\infty^{(0)})},\\[3pt]
 E_N^{(2)}&=E_N^{(1)}
 +\frac{\ii}{\tau(E_N^{(1)})}\ln\!\left[
 \mathcal L_{p,p+1}(E_N^{(1)})\mathcal R_{p+1,p}(E_N^{(1)})
 \left(\frac{\beta_p(E_N^{(1)})}{\beta_{p+1}(E_N^{(1)})}\right)^N\right].
 \end{aligned}
\end{equation}
The first line is Eq.~\eqref{sm:eq:gbzshift} evaluated at $E_\infty^{(0)}$.
For the second, we recompute all waves, reflection amplitudes and group velocities at $E_N^{(1)}$, following the same middle pair.
Thus both $\Lambda$ and $\tau$ are updated at $E_N^{(1)}$.
We repeat the second line with each new energy until the magnitude of the logarithm falls below the desired tolerance.

\subsection{Energy-dependent crossover length}
\label{sm:subsec:firstcontact}

For a given width $W$ and a fixed pair of ends, how short can the strip be before we need more than two waves?
We choose a point $E_\infty$ on the 1D GBZ spectrum.
As we shorten the strip, we follow the energy $E_N$ at which the two middle waves have the same relative phase as at $E_\infty$ [Eq.~\eqref{sm:eq:fixedphase}],
\[
 \operatorname{Re}\Delta k(E_N)=\Delta k(E_\infty).
\]

To see when a neighboring wave can contribute, consider the round trip $F_1$ in Eq.~\eqref{sm:eq:singleloops}.
Replacing $\beta_p$ by $\beta_{p-1}$ introduces an extra propagation factor $(\beta_{p-1}/\beta_p)^N$.
Similarly, replacing $\beta_{p+1}$ by $\beta_{p+2}$ introduces $(\beta_{p+1}/\beta_{p+2})^N$.
When either ratio reaches unit modulus, propagation no longer suppresses the corresponding round trip relative to $F_1$.
The additional wave can then contribute if the ends allow this round trip.

We denote by $E_c$ the first energy along this path at which
\[
 |\beta_{p-1}(E_c)|=|\beta_p(E_c)|
 \qquad\text{or}\qquad
 |\beta_{p+1}(E_c)|=|\beta_{p+2}(E_c)|.
\]
Each equality defines a curve in the complex energy plane.
For the chosen $E_\infty$, the first intersection of the fixed-phase path with either curve determines $E_c$.
The two contacts may occur at different lengths, $N_{c1}^-$ and $N_{c1}^+$, respectively.
When both occur, the larger of the two gives $N_{c1}$ because we approach the crossover from large $N$.
For reciprocal pairs $\beta$ and $1/\beta$, the two contacts occur simultaneously.

At $E_c$, we calculate the reflection gain $2\Lambda=\ln|\mathcal L_{p,p+1}\mathcal R_{p+1,p}|$ using the root ordering just before contact.
Since $N$ enters Eq.~\eqref{sm:eq:loopfactor} only through $(\beta_p/\beta_{p+1})^N$, we can solve explicitly for $N_{c1}$.
Balancing the reflection gain against the attenuation over one round trip [Eq.~\eqref{sm:eq:logerror}] gives Eq.~\eqref{eq:Nc} of the Letter,
\begin{equation}\label{sm:eq:firstlength}
 N_{c1}(E_\infty)\simeq
 \frac{2\Lambda(E_c,W)}{\mu_{p+1}(E_c)-\mu_p(E_c)} .
\end{equation}

We follow the same level in the four-wave approximation and denote by $E_{c2}$ the first energy at which
\[
 |\beta_{p-2}(E_{c2})|=|\beta_{p-1}(E_{c2})|
 \qquad\text{or}\qquad
 |\beta_{p+2}(E_{c2})|=|\beta_{p+3}(E_{c2})|.
\]
To estimate $N_{c2}$, we sample these curves and solve the four-wave equation [Eq.~\eqref{sm:eq:truncated} with $r=2$] for $N$.
The same reasoning extends to higher orders.
Truncating the standing-wave equation gives an approximate criterion at each order.
Beyond two waves, several distinct propagation factors enter the equation, so in general we cannot obtain an explicit expression like Eq.~\eqref{sm:eq:firstlength}.

The finite-size shift in Eq.~\eqref{sm:eq:gbzshift} already occurs within the two-wave approximation.
To identify the onset of the dimensional crossover near $E_\infty$, it suffices to compare $N$ with $N_{c1}(E_\infty)$.
As the strip widens and $N_{c1}(E_\infty)$ grows past $N$, two waves cease to suffice and this part of the spectrum leaves the 1D GBZ regime.
The higher crossover lengths indicate how many waves we need beyond this point.

\section{Application to an analytically tractable model}
\label{sm:sec:modeltest}

For the model in Eq.~\eqref{eq:stripmodel} of the Letter, we obtain the bulk waves, the 1D GBZ spectrum, and the equal-modulus lines analytically (Sec.~\ref{sm:subsec:exactbands}).
We use these waves to construct the boundary columns for three types of ends (Sec.~\ref{sm:subsec:modelcolumns}).
In Sec.~\ref{sm:subsec:cases}, we test the two- and four-wave approximations on a rectangle and recover the full spectrum of a three-chain strip using all six waves.
Finally, we study the width dependence of the crossover lengths (Sec.~\ref{sm:subsec:crossings}) and the effects of boundary disorder and staircase ends (Sec.~\ref{sm:subsec:steps}).

\subsection{Bulk waves, GBZ spectrum, and equal-modulus lines}
\label{sm:subsec:exactbands}

For a strip with open boundaries along $y$, the Bloch Hamiltonian $H(k_x,k_y)=2\ii\cos k_x+\tfrac12\cos(k_x+k_y)$ becomes
\begin{equation}\label{sm:eq:modelbulk}
 H(\beta)=T_{-1}\beta^{-1}+T_1\beta,\qquad
 (T_{\pm1})_{yy'}=\ii\delta_{yy'}+\tfrac14\delta_{y',y\pm1},\qquad 1\le y,y'\le W .
\end{equation}

\noindent\textit{GBZ spectrum.}---The transverse wave numbers are $\theta_m=m\pi/(W+1)$.
The characteristic equation factorizes as
\begin{equation}\label{sm:eq:modelbands}
 \det[EI_W-H(\beta)]=\prod_{m=1}^{W}[E-E_m(\beta)]=0,\qquad
 E_m(\beta)=c_m+\ii(\beta+\beta^{-1}),\qquad
 c_m=\tfrac12\cos\theta_m .
\end{equation}
Here $p=q=W$.
At fixed $E$, the equation $E_m(\beta)=E$ gives a pair of reciprocal roots $\beta_{m,\pm}$ for each band $m$.
We order all $2W$ roots by modulus.
For roots of equal modulus, we choose the order so that reciprocal partners occupy ranks $j$ and $2W+1-j$.
As $E$ varies, each root retains its band index $m$, but its rank $j$ can change.

The 1D GBZ spectrum consists of $W$ vertical line segments, one for each band.
On the segment $\operatorname{Re}E=c_m$ with $|\operatorname{Im}E|\le 2$, the roots of band $m$ form the middle pair, with
\begin{equation}\label{sm:eq:modelgbz}
 |\beta_W|=|\beta_{W+1}|=1,\qquad E_\infty=c_m+2\ii\cos k_W .
\end{equation}

\noindent\textit{Bulk wavefunction.}---Let $m_j$ be the band index of $\beta_j$.
For distinct roots, the bulk expansion in Eq.~\eqref{sm:eq:bulksum} reads
\begin{equation}\label{sm:eq:modelwaves}
 [u_j]_y=\beta_j^{-y}\sin(y\theta_{m_j}),\qquad
 \psi_{x,y}=\sum_{j=1}^{2W} C_j\beta_j^{x-y}\sin(y\theta_{m_j}) .
\end{equation}

\noindent\textit{Group velocities.}---Wave $j$ has group velocity $v_j=\beta_j^{-1}-\beta_j$.
To evaluate the finite-size energy shift in Eq.~\eqref{sm:eq:gbzshift}, we need the velocities of the two middle waves at $E_\infty$,
\begin{equation}\label{sm:eq:modelvelocities}
 v_W^\infty=-v_{W+1}^\infty=-2\ii\sin k_W .
\end{equation}

\noindent\textit{Crossover energy.}---At fixed $\operatorname{Im}E$, the two roots of band $m$ move closer to the unit circle as $\operatorname{Re}E$ approaches $c_m$.
The band with $c_m$ closest to $\operatorname{Re}E$ therefore supplies the middle pair.
On the midline between adjacent GBZ segments, the two contacts in Sec.~\ref{sm:subsec:firstcontact} occur simultaneously,
\begin{equation}\label{sm:eq:modelcontact}
 \operatorname{Re}E=\frac{c_m+c_{m+1}}{2} \quad\Longrightarrow\quad
 |\beta_{W-1}|=|\beta_W|,\qquad |\beta_{W+1}|=|\beta_{W+2}| .
\end{equation}
The crossover energy $E_c$ is the first point where the fixed-phase path from $E_\infty$ meets one of these lines.
More generally, the roots of bands $m$ and $m+r$ exchange ranks across their midline ($1\le r\le W-m$),
\begin{equation}\label{sm:eq:modelouter}
 \operatorname{Re}E=\frac{c_m+c_{m+r}}{2} \quad\Longrightarrow\quad
 |\beta_{W-r}|=|\beta_{W-r+1}|,\qquad |\beta_{W+r}|=|\beta_{W+r+1}| .
\end{equation}

\vspace{0pt}
\subsection{Construction of the boundary columns}
\label{sm:subsec:modelcolumns}

At fixed $E$ and $W$, changing the ends leaves the bulk waves unchanged.
To construct $\ell_j$ and $r_j$, we take the $j$th term of Eq.~\eqref{sm:eq:modelwaves} and evaluate it at the two ends,
\begin{equation}\label{sm:eq:modelplanes}
 (\psi_0,\psi_1)=C_j(u_j,\beta_j u_j),\qquad
 (\psi_N,\psi_{N+1})=C_j\beta_j^N(u_j,\beta_j u_j).
\end{equation}
We substitute these amplitudes into the boundary conditions and collect all terms on the left-hand side.
The coefficients of $C_j$ form $\ell_j$ at the left end and $\beta_j^N r_j$ at the right end [Eq.~\eqref{sm:eq:boundarymatrix}].

\smallskip
\noindent\textit{Clean, flat ends.}---For a rectangle without impurities, the two boundary conditions are $\psi_0=0$ and $\psi_{N+1}=0$.
Reading off the coefficients in Eq.~\eqref{sm:eq:modelplanes} gives
\begin{equation}\label{sm:eq:modelclean}
 \ell_j=u_j,\qquad r_j=\beta_j u_j.
\end{equation}
The right boundary condition acts at $x=N+1$, so one factor of $\beta_j$ remains in $r_j$ after we factor out $\beta_j^N$.

\smallskip
\noindent\textit{Flat ends with impurities.}---The diagonal matrices $V_{\rm L}$ and $V_{\rm R}$ specify the on-site potentials at $x=1$ and $x=N$, respectively.
For the disorder considered in the End Matter, their diagonal entries are drawn independently and uniformly from $[-V,V]$.
With the hopping matrices in Eq.~\eqref{sm:eq:modelbulk}, the boundary conditions in Eq.~\eqref{sm:eq:impurityends} read
\begin{equation}\label{sm:eq:modelimpuritybc}
 T_{-1}\psi_0-V_{\rm L}\psi_1=0,\qquad
 T_1\psi_{N+1}-V_{\rm R}\psi_N=0 .
\end{equation}
Substituting Eq.~\eqref{sm:eq:modelplanes} into Eq.~\eqref{sm:eq:modelimpuritybc} gives the columns of Eq.~\eqref{sm:eq:disordercolumns},
\begin{equation}\label{sm:eq:modelimpuritycolumns}
 \begin{aligned}
 \ell_j&=T_{-1}u_j-\beta_j V_{\rm L}u_j,\\
 r_j&=\beta_j T_1u_j-V_{\rm R}u_j.
 \end{aligned}
\end{equation}

\smallskip
\noindent\textit{Three chains with an irregular left end.}---We add the four sites in Fig.~\ref{fig:leftend}(a) of the End Matter to the left end of a clean strip of width $W=3$.
The site $(0,2)$ has on-site potential $V$ and couples to $(0,3)$ through $t'$.
Only these two sites couple directly to the bulk.
With $\phi_{\rm L}=(\phi_{0,2},\phi_{0,3},\phi_{-1,3},\phi_{-2,3})^T$, the first block row of Eq.~\eqref{sm:eq:blockrows} becomes
\begin{equation}\label{sm:eq:modelleftend}
 (EI_4-H_{\rm L})\phi_{\rm L}=
 \begin{pmatrix}
 \ii\psi_{1,2}+\tfrac14\psi_{1,3}\\
 \ii\psi_{1,3}\\
 0\\
 0
 \end{pmatrix},\qquad
 H_{\rm L}=\begin{pmatrix}
 V&t'&0&0\\
 t'&0&\ii&0\\
 0&\ii&0&\ii\\
 0&0&\ii&0
 \end{pmatrix}.
\end{equation}
With $\psi_{0,y}=\phi_{0,y}$ and $\phi_{0,1}=0$ [Eq.~\eqref{eq:allbc}], we eliminate $\phi_{-1,3}$ and $\phi_{-2,3}$ and write the three remaining conditions in the form of Eq.~\eqref{sm:eq:nearestmap},
\[
 \underbrace{\begin{pmatrix}
 1&0&0\\
 0&E-V&-t'\\
 0&-t'&\varepsilon
 \end{pmatrix}}_{L_0}\,
 \underbrace{\begin{pmatrix}\psi_{0,1}\\\psi_{0,2}\\\psi_{0,3}\end{pmatrix}}_{\psi_0}
 =
 \underbrace{\begin{pmatrix}
 0&0&0\\
 0&\ii&\tfrac14\\
 0&0&\ii
 \end{pmatrix}}_{L_1}\,
 \underbrace{\begin{pmatrix}\psi_{1,1}\\\psi_{1,2}\\\psi_{1,3}\end{pmatrix}}_{\psi_1},
\]
where $\varepsilon=E+E/(E^2+1)$ for $E\ne\pm\ii$ [Eq.~\eqref{eq:threebc} of the End Matter].
At the flat right end, $R_1=I_3$ and $R_0=0$.
Substituting these matrices into Eq.~\eqref{sm:eq:nearestcolumns} gives the boundary columns for the six waves in Eq.~\eqref{eq:sixwaves}.
Writing $u_{jy}\equiv[u_j]_y$, we obtain
\begin{equation}\label{sm:eq:modelthreecolumns}
 \ell_j=(L_0-\beta_j L_1)u_j=\begin{pmatrix}
 u_{j1}\\[2pt]
 (E-V)u_{j2}-t'u_{j3}-\beta_j(\ii u_{j2}+\tfrac14u_{j3})\\[2pt]
 \varepsilon u_{j3}-t'u_{j2}-\ii\beta_j u_{j3}
 \end{pmatrix},\qquad
 r_j=\beta_j u_j,\qquad j=1,\ldots,6 .
\end{equation}
The left column reproduces Eq.~\eqref{eq:column} of the End Matter.
At $E=\pm\ii$, the last two rows of Eq.~\eqref{sm:eq:modelleftend} instead impose $\phi_{0,3}=0$.
The third rows of $L_0$ and $L_1$ then become $(0,0,1)$ and $(0,0,0)$, respectively, so that $[\ell_j]_3=u_{j3}$.

\subsection{Two-wave, four-wave, and full six-wave solutions}
\label{sm:subsec:cases}

In the first two cases we consider rectangles of width $W=7$ with clean, flat ends.
We match two or four waves to determine $E_N$, but use all 14 bulk waves to calculate the reflection matrices [Eqs.~\eqref{sm:eq:reflection} and~\eqref{sm:eq:modelclean}] and reconstruct the wavefunction.
We use shifted inverse iteration to obtain the reference eigenvalue $E_{\rm OBC}$ and its eigenstate for the finite strip.

\begin{figure}[htbp]
 \centering
 \includegraphics[width=178mm]{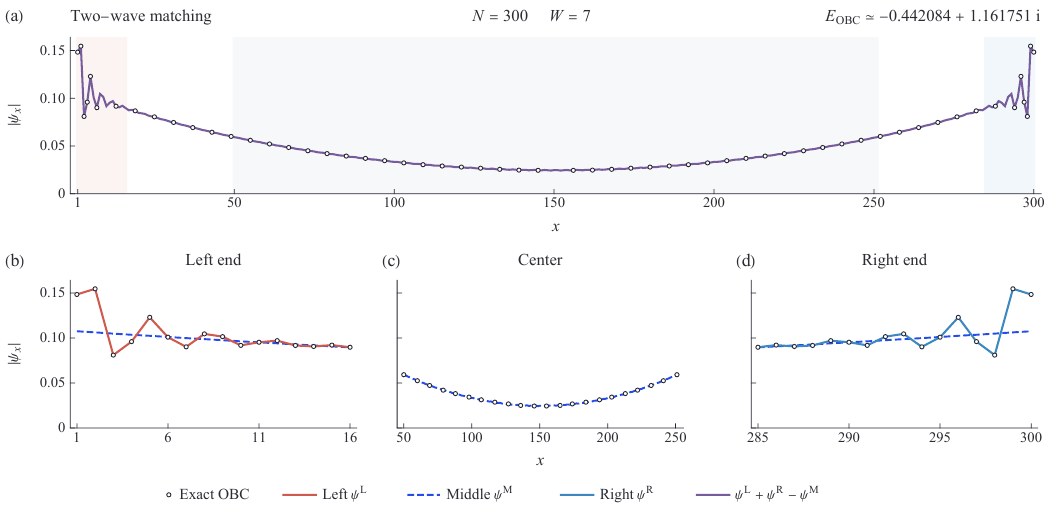}
 \caption{\label{sm:fig:leading}Two-wave approximation for the state marked in Fig.~\ref{fig:gainstates} of the Letter ($W=7$, $N=300$, $E_{\rm OBC}\simeq-0.442084+1.161751\ii$).
 (a) Cell amplitude of the reconstructed wavefunction [Eq.~\eqref{sm:eq:join}, purple curve] and the exact OBC eigenstate (open circles).
 (b)--(d) Enlargements of the shaded regions at the left end, in the center and at the right end.
 The dashed blue curve shows the sum of the two matched waves.
 The red and light blue curves include the additional waves reflected at the left and right ends, respectively.
 Only a subset of the exact data points is shown in (a) and (c).}
\end{figure}

\smallskip
\noindent\textit{Case 1. Two waves at $N=300$.}---For each of the seven GBZ segments in Fig.~\ref{fig:gainstates} of the Letter, we substitute the velocities of waves 7 and 8 [Eq.~\eqref{sm:eq:modelvelocities}] into Eq.~\eqref{sm:eq:gbzshift}.
The leading shift is
\begin{equation}\label{sm:eq:casesshift}
 E_N-E_\infty\simeq\frac{2\Lambda(E_\infty,W)}{N}\sin k_7 .
\end{equation}
The shift is horizontal since both $\Lambda$ and $k_7$ are real.
It is largest on the two outermost bands and points toward the center of the spectrum.
On the central band ($m=4$), the two determinants in each reflection ratio [Eq.~\eqref{sm:eq:cramer}] have equal moduli, which means $\Lambda=0$ and the band stays on the imaginary axis.

For unit-normalized $u_j$, inversion symmetry gives equal gains at the two ends on the GBZ.
The red curves in Fig.~\ref{fig:gainstates} include only the left end and thus lie halfway between the black GBZ lines and the blue curves for both ends.
Near a sharp peak, the gain can decrease appreciably over the predicted displacement.

To obtain the discrete levels, we use bisection along each GBZ segment to locate the starting energies $E_\infty^{(0)}$ for which the round-trip factor is real and positive [Sec.~\ref{sm:subsec:iteration}].
We order the middle pair so that $2\Lambda\geq0$ and iterate Eq.~\eqref{sm:eq:update}.
Of the 2082 starting energies, eight still give errors above $10^{-5}$ after five updates.
After six, the largest distance to the nearest OBC eigenvalue is $5.07\times10^{-6}$.
The 2082 trials reach 2078 distinct levels out of 2100.

\begin{samepage}
The table shows the updates for the state in Fig.~\ref{sm:fig:leading}, starting on the leftmost band ($m=7$).
The error is the distance to the nearest OBC eigenvalue.
\[
 \setlength{\arraycolsep}{7pt}
 \renewcommand{\arraystretch}{1.32}
 \begin{array}{c c c}
 \text{Input energy} & \text{Updated energy} & \text{Error}\\
 \hline
 E_\infty^{(0)}\simeq-0.4619397662556+1.1615696696648\ii & E_N^{(1)}\simeq-0.4420263489927+1.1615696696648\ii & 1.90\times10^{-4}\\
 E_N^{(1)}\simeq-0.4420263489927+1.1615696696648\ii & E_N^{(2)}\simeq-0.4420832247935+1.1617521649751\ii & 1.23\times10^{-6}\\
 E_N^{(2)}\simeq-0.4420832247935+1.1617521649751\ii & E_N^{(3)}\simeq-0.4420838743494+1.1617511140205\ii & 7.91\times10^{-9}\\
 E_N^{(3)}\simeq-0.4420838743494+1.1617511140205\ii & E_N^{(4)}\simeq-0.4420838664974+1.1617511152601\ii & 5.10\times10^{-11}\\
 E_N^{(4)}\simeq-0.4420838664974+1.1617511152601\ii & E_N^{(5)}\simeq-0.4420838665364+1.1617511152932\ii & 1.03\times10^{-11}\\
 E_N^{(5)}\simeq-0.4420838665364+1.1617511152932\ii & E_N^{(6)}\simeq-0.4420838665364+1.1617511152929\ii & 1.00\times10^{-11}
 \end{array}
\]
For this state, the error falls below $10^{-5}$ after two iterations.
\end{samepage}

Figure~\ref{sm:fig:leading}(a) shows the state in Fig.~\ref{fig:state} of the End Matter on a linear scale.
The sum of waves 7 and 8, $\psi_x^{\rm M}$, reproduces the profile in the center but misses the oscillations near the ends.
The local solutions $\psi_x^{\rm L}$ and $\psi_x^{\rm R}$ capture these oscillations at the left and right ends, respectively [Figs.~\ref{sm:fig:leading}(b)--(d)].

\smallskip
\noindent\textit{Case 2. Four waves at $N=150$.}---The dashed line in Fig.~\ref{fig:subleading}(a) of the End Matter lies at $\operatorname{Re}E=(c_1+c_2)/2\simeq0.407747$ [Eq.~\eqref{sm:eq:modelcontact}].
As a level from band 1 crosses this line to the left, its roots move from ranks 7 and 8 to ranks 6 and 9.
Waves 7 and 8 now belong to band 2, so we match all four waves.

Starting from each of the 38 OBC eigenvalues in Fig.~\ref{fig:subleading}(a), we solve the two- and four-wave equations [Eqs.~\eqref{sm:eq:twowave} and~\eqref{sm:eq:fournull}].
We count a level as reproduced if a solution lies within $10^{-3}$ of it.
Two waves reproduce 25 of these levels (blue), while the remaining 13 (red) require four waves.

Figure~\ref{fig:subleading}(b) shows the energy error for the real level associated with $E_\infty=c_1$.
For each odd $N$ shown, we compare the largest nonnegative real root of each truncated equation with that of the full equation.
As $N$ decreases from 265 to 261, the two-wave error jumps from $5.52\times10^{-7}$ to $0.0792$.
With four waves, the error stays below $10^{-7}$ down to $N=95$.
Adding waves 5 and 10 gives an error of $5.07\times10^{-5}$ at $N=63$.

\begin{figure}[htbp]
 \centering
 \includegraphics[width=178mm]{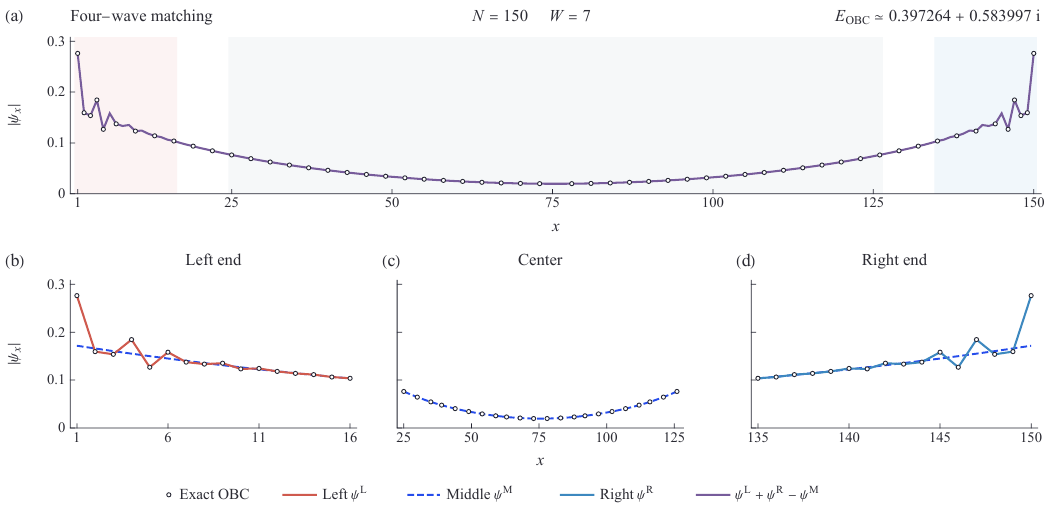}
 \caption{\label{sm:fig:four}Four-wave approximation for a state in the spectral window of Fig.~\ref{fig:subleading}(a) of the End Matter ($W=7$, $N=150$, $E_{\rm OBC}\simeq0.397264+0.583997\ii$).
 (a) Reconstructed cell amplitude (purple curve) and exact OBC result (open circles).
 (b)--(d) Enlargements at the left end, in the center and at the right end.
 The dashed blue curve now shows the sum of waves 6 through 9.
 The normalization, colors and sampling of the exact data follow Fig.~\ref{sm:fig:leading}.}
\end{figure}

Figure~\ref{sm:fig:four}(a) shows another state in the spectral window of Fig.~\ref{fig:subleading}(a).
For this state, the four-wave equation gives $E_N\simeq0.397263686414+0.583996808290\ii$, with $|E_N-E_{\rm OBC}|\simeq2.21\times10^{-10}$.
Here $\psi_x^{\rm M}$ is the sum of waves 6 through 9 [Eq.~\eqref{sm:eq:fourwaves}].
As in Fig.~\ref{sm:fig:leading}, $\psi_x^{\rm M}$ reproduces the profile in the center, while $\psi_x^{\rm L}$ and $\psi_x^{\rm R}$ capture the oscillations at the left and right ends, respectively [Figs.~\ref{sm:fig:four}(b)--(d)].

\begin{figure}[htbp]
 \centering
 \includegraphics[width=124mm]{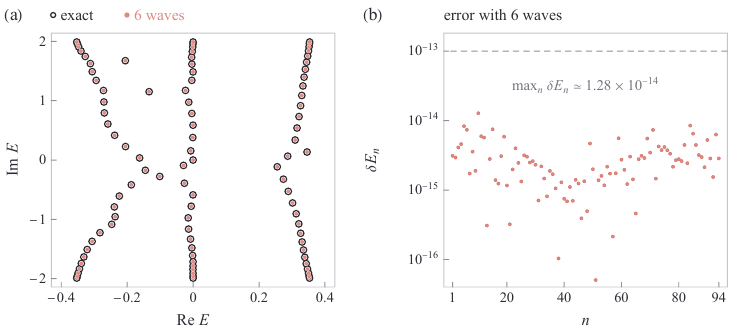}
 \caption{\label{sm:fig:sixspectrum}Spectrum of the three chains with the irregular left end in Fig.~\ref{fig:leftend}(a) of the End Matter and a flat right end ($N=30$, $V=1$, $t'=1/2$).
 (a) Open circles show the eigenvalues $E_n^{\rm ED}$ from direct diagonalization and light red dots show the roots $E_n^{(6)}$ of the full six-wave expansion.
 (b) Absolute difference $\delta E_n=|E_n^{(6)}-E_n^{\rm ED}|$ for each pair.
 We match each root to its nearest eigenvalue in the complex plane and number the pairs by increasing $\operatorname{Im}E_n^{\rm ED}$.
 The dashed line marks $10^{-13}$.}
\end{figure}

\begin{samepage}
\noindent\textit{Case 3. All six waves for three chains.}---We consider the three chains in Fig.~\ref{fig:leftend}(a) of the End Matter, with an irregular left end, a flat right end, $V=1$ and $t'=1/2$.
Substituting the boundary columns in Eq.~\eqref{sm:eq:modelthreecolumns} into Eq.~\eqref{sm:eq:cramer} gives the reflection matrices at both ends.
Since $p=q=3$, setting $r=3$ in Eq.~\eqref{sm:eq:truncated} retains all six waves.
For $N=30$, solving this equation yields all $3N+4=94$ eigenvalues. Each matches a distinct eigenvalue obtained by direct diagonalization [Fig.~\ref{sm:fig:sixspectrum}(a)]. The maximum absolute difference is $1.28\times10^{-14}$ [Fig.~\ref{sm:fig:sixspectrum}(b)].\par
\end{samepage}

At $E=0.3+0.5\ii$, Eqs.~\eqref{eq:L34} and~\eqref{eq:R43} of the End Matter give the reflection gain
\[
 2\Lambda=\ln|\mathcal L_{34}\mathcal R_{43}|\simeq1.22.
\]
Making the left end flat by setting $\ell_j=u_j$ raises $2\Lambda$ to $5.21$.

\subsection{Dimensional crossover and its width dependence}
\label{sm:subsec:crossings}
We return to the clean rectangle and follow the level that starts at the center of the rightmost GBZ line, $E_\infty=c_1$.
For odd $W$ and odd $N$, we track the largest real eigenvalue as $N$ decreases.
We keep the band label $m=1$ fixed and track the ranks of its two roots in the list ordered by modulus.

\smallskip
\noindent\textit{First and second crossings.}---On the real axis, Eq.~\eqref{sm:eq:modelbands} gives $|\mu_j|=\operatorname{arsinh}(|E-c_{m_j}|/2)$.
The band closest to $E$ therefore supplies the middle pair.
The roots of band 1 first exchange ranks with those of band 2 and then with those of band 3 [Eqs.~\eqref{sm:eq:modelcontact} and~\eqref{sm:eq:modelouter}].
The two crossing energies are
\begin{equation}\label{sm:eq:crossenergies}
 E_{c1}=\frac{c_1+c_2}{2},\qquad E_{c2}=\frac{c_1+c_3}{2}.
\end{equation}
At the first crossing the roots of band 1 move from ranks $(W,W+1)$ to $(W-1,W+2)$.
At the second they move to $(W-2,W+3)$.
Following the same level thus requires first four and then six waves.

Figure~\ref{fig:crossoverlength}(a) of the Letter shows how these changes enter the standing-wave equation for $W=7$.
At each $N$, we sum diagrams with the same sets of participating waves before taking the modulus.
We divide each modulus by the largest one and group the terms by the minimum number of middle waves needed to include them.
As $N$ decreases from 265 to 261, the largest relative contribution in the four-wave group rises from $8.38\times10^{-5}$ to nearly unity.
The corresponding change in the six-wave group is from $8.08\times10^{-6}$ at $N=97$ to $0.727$ at $N=93$.

\smallskip
\noindent\textit{Crossover lengths.}---We use the root ordering just before each crossing.
At the first crossing, we substitute $E_{c1}$ into Eq.~\eqref{sm:eq:firstlength} to obtain $N_{c1}$.
Just before the second crossing, band 2 supplies the middle pair $(\beta_W,\beta_{W+1})$ and band 1 supplies the next pair $(\beta_{W-1},\beta_{W+2})$.
Following Sec.~\ref{sm:subsec:firstcontact}, we fix $E=E_{c2}$ and solve the four-wave equation [Eq.~\eqref{eq:fourwaves} of the End Matter] numerically for $N_{c2}$,
\begin{equation}\label{sm:eq:secondlength}
 1+F_1(E_{c2},N_{c2})+F_{21}(E_{c2},N_{c2})+F_{22}(E_{c2},N_{c2})=0 .
\end{equation}
For $W=7$, we find $N_{c1}\simeq261.50$ and $N_{c2}\simeq94.63$, in agreement with the filled circles in Fig.~\ref{fig:crossoverlength}(b) of the Letter.

In this model, $F_1$ and $F_{22}$ dominate Eq.~\eqref{sm:eq:secondlength} near the second crossing, so $F_1+F_{22}\simeq0$.
The propagation factor of band 2 cancels in $F_{22}/F_1$ [Eqs.~\eqref{sm:eq:singleloops} and~\eqref{sm:eq:doubleloops}], leaving $(\beta_{W-1}/\beta_{W+2})^N$.
Solving $|F_{22}/F_1|\simeq1$ for $N$ gives
\begin{equation}\label{sm:eq:graylength}
 N_{c2}\simeq
 \left[
 \frac{\ln\!\left|\det\mathcal L^{(2)}\det\mathcal R^{(2)}/
 (\mathcal L_{W,W+1}\mathcal R_{W+1,W})\right|}
 {\mu_{W+2}-\mu_{W-1}}
 \right]_{E_{c2}} .
\end{equation}
We evaluate Eqs.~\eqref{sm:eq:firstlength} and~\eqref{sm:eq:graylength} at each $W$ to obtain the black and gray lines in Fig.~\ref{fig:crossoverlength}(b), respectively.

\smallskip
\noindent\textit{Width dependence.}---In both equations, the numerator is a logarithmic reflection gain and the denominator is the difference in growth rates between the two roots of band 1.
At fixed $m$, $\theta_m=m\pi/(W+1)$ tends to zero as $W$ increases, so $c_m\simeq\tfrac12-\theta_m^2/4$.
Using Eqs.~\eqref{sm:eq:modelbands} and~\eqref{sm:eq:crossenergies}, we obtain
\begin{equation}\label{sm:eq:outergap}
 \begin{aligned}
 \left.(\mu_{W+1}-\mu_W)\right|_{E_{c1}}
 &=2\operatorname{arsinh}\!\left(\frac{c_1-c_2}{4}\right)
 \simeq\frac{3\pi^2}{8(W+1)^2},\\[3pt]
 \left.(\mu_{W+2}-\mu_{W-1})\right|_{E_{c2}}
 &=2\operatorname{arsinh}\!\left(\frac{c_1-c_3}{4}\right)
 \simeq\frac{\pi^2}{(W+1)^2}.
 \end{aligned}
\end{equation}
The denominators thus give both lengths a factor of $(W+1)^2$.
The gains vary more slowly with $W$.
The band spacings thus explain why both lengths grow roughly as $W^2$ over this range.

Along the dashed line $N=30W$, the three rectangles have the same aspect ratio.
For $W=5$, $N=150$ exceeds $N_{c1}\simeq131$.
For $W=7$, $N=210$ lies between the two crossings.
For $W=15$, $N=450$ falls below $N_{c2}\simeq477$ from Eq.~\eqref{sm:eq:secondlength}.
The same part of the spectrum therefore needs two, four and at least six waves, respectively.

\subsection{Effects of end geometry and disorder}
\label{sm:subsec:steps}
With the same bulk Hamiltonian [Eq.~\eqref{sm:eq:modelbulk}], disorder at the ends can lower $N_{c1}$, while staircase ends can eliminate the crossover altogether.

\smallskip
\noindent\textit{Disorder at the ends.}---At fixed $E_c$ and $W$, the random potentials in Eq.~\eqref{sm:eq:modelimpuritycolumns} affect only the reflection gain in Eq.~\eqref{sm:eq:firstlength}.
For the interior line in Fig.~\ref{fig:crossover}, we fix $\theta_m=\pi/4$ as $W$ increases.
At $E_c=(c_m+c_{m+1})/2$, we find
\begin{equation}\label{sm:eq:interiorgap}
 \mu_{W+1}-\mu_W
 =2\operatorname{arsinh}\!\left(\frac{c_m-c_{m+1}}{4}\right)
 \simeq\frac{\pi\sin\theta_m}{4(W+1)} .
\end{equation}
For clean ends, the gain grows roughly as $W$, so $N_{c1}\sim W^2$.
With disorder, the median gain saturates at $2\ln(1/V)+O(1)$ [Fig.~\ref{fig:crossover}(a)], giving $N_{c1}\sim W\ln(1/V)$ [Fig.~\ref{fig:crossover}(b)].
On the outermost line, the denominator scales as $W^{-2}$ [Eq.~\eqref{sm:eq:outergap}], so $N_{c1}$ still grows roughly as $W^2$ even if the gain saturates.

Figure~\ref{fig:crossover} follows a single reference energy.
To test whether end disorder also improves the two-wave approximation across the spectrum, we use the 300-site rectangle ($W=5$, $N=60$) discussed in the Letter.
We solve Eq.~\eqref{sm:eq:twowave} by Newton's method, using the eigenvalues from direct diagonalization and points on all five GBZ lines as initial guesses.
With clean ends, 248 of the 300 eigenvalues lie within $10^{-2}$ of a two-wave solution.
At $V=0.3$, this count rises to 296 (median over 600 realizations).

\smallskip
\noindent\textit{Staircase ends.}---Can two waves give the entire spectrum at any size?
In Eq.~\eqref{sm:eq:modelwaves}, the two reciprocal waves of mode $m$ vary as $\beta_W^{\pm(x-y)}\sin(y\theta_m)$.
At a flat end, $x$ is fixed and the relative phase generally varies from row to row.
To make the waves cancel on every row without mixing transverse modes, we choose each end along a line of constant $x-y$.

\begin{figure}[htbp]
 \centering
 \includegraphics[width=178mm]{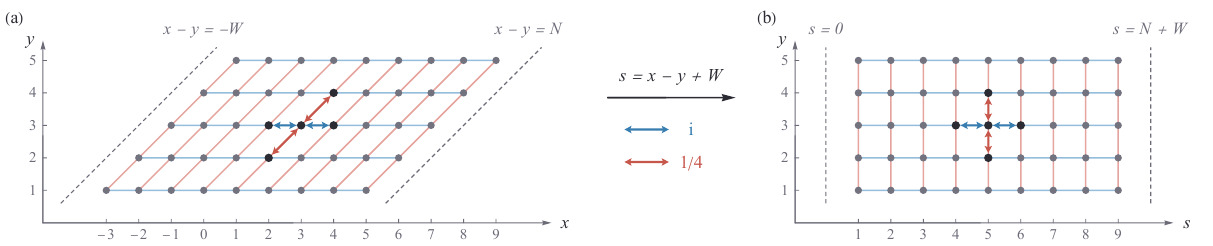}
 \caption{\label{sm:fig:staircase}Staircase ends for the model in Eq.~\eqref{eq:stripmodel} of the Letter ($N=W=5$).
 The arrows highlight the same four bonds in (a) the $(x,y)$ lattice and (b) the $9\times5$ rectangle in $(s,y)$.
 The hopping amplitude in either direction is $\ii$ on blue bonds and $1/4$ on red bonds.
 Dashed lines mark the nodes at the two ends.}
\end{figure}

Starting from a clean rectangle, we add $W-y$ sites to the left of row $y$ and $y-1$ sites to its right [Fig.~\ref{sm:fig:staircase}(a)].
The change of coordinates $s=x-y+W$ maps this parallelogram onto a rectangle with $1\le s\le N+W-1$ and $1\le y\le W$ [Fig.~\ref{sm:fig:staircase}(b)].
A horizontal hop changes $s$ by $\pm1$ at fixed $y$.
For a diagonal hop, $\Delta x=\Delta y=\pm1$, so $s$ stays fixed and the hop becomes vertical.

The Hamiltonian thus separates in $s$ and $y$. Imposing nodes at $s=0$ and $s=N+W$ gives
\begin{equation}\label{sm:eq:stepspectrum}
 \psi_{x,y}\propto\sin\!\left(\frac{n\pi s}{N+W}\right)\sin(y\theta_m),
 \qquad
 E=c_m+2\ii\cos\!\left(\frac{n\pi}{N+W}\right),
 \qquad n=1,\ldots,N+W-1 .
\end{equation}
The two nodes lie at $x-y=-W$ and $x-y=N$.
Matching the coefficients of the two waves as in Eq.~\eqref{sm:eq:match} gives
\begin{equation}\label{sm:eq:stepreflection}
 \mathcal L_{W,W+1}=-\beta_W^{2W},\qquad
 \mathcal R_{W+1,W}=-1,\qquad
 \beta_W^{2(N+W)}=1 .
\end{equation}
Both reflection amplitudes have unit modulus, so the gain vanishes.
Equation~\eqref{sm:eq:stepspectrum} gives all $W(N+W-1)$ independent states, each built from just two waves of one transverse mode.
Two waves thus suffice for every $N$ and $W$, and the dimensional crossover disappears.

\section{Numerical stability in the presence of a strong skin effect}
\label{sm:sec:long}
\begingroup
\setlength{\intextsep}{6pt plus 2pt minus 2pt}
We use a similarity transformation to obtain a reference spectrum for testing direct diagonalization and the standing-wave method.
The transformation also shows why the exponential factors cancel on each round trip.

We introduce a skin effect in the clean rectangle of Sec.~\ref{sm:sec:modeltest} through nonreciprocal horizontal hopping,
\begin{equation}\label{sm:eq:longmodel}
 H_\kappa(k_x,k_y)=2\ii\cos(k_x-\ii\kappa)+\tfrac12\cos(k_x+k_y).
\end{equation}
Since diagonal hopping preserves $x-y$, the similarity transformation
\begin{equation}\label{sm:eq:longgauge}
 \psi^{(\kappa)}_{x,y}=\ee^{-\kappa(x-y)}\psi^{(0)}_{x,y}
\end{equation}
localizes the right eigenstates near the left end for $\kappa>0$ while leaving every OBC eigenvalue unchanged.
The $\kappa=0$ spectrum thus provides a reference for any $N$ and $W$.

For $W=7$ and $\kappa=0.3$, we test both methods in double precision (about 16 significant digits).
For each of the $7N$ eigenvalues from direct diagonalization, we find the nearest level of the $\kappa=0$ rectangle, also computed in double precision.
Figure~\ref{sm:fig:accuracy}(a) shows the largest distance at each $N$.
Among the sampled lengths, this maximum first exceeds $10^{-2}$ at $N=100$ and reaches $8.56\times10^{-2}$ at $N=120$.

Each $\kappa=0$ root $\beta_j$ becomes $\ee^{-\kappa}\beta_j$ [Eqs.~\eqref{sm:eq:modelwaves} and~\eqref{sm:eq:longgauge}].
For a round trip in waves $a$ and $b$, Eq.~\eqref{sm:eq:round} gives
\[
 \underbrace{(\ee^{-\kappa}\beta_a)^N}_{\text{rightward}}
 \underbrace{(\ee^{-\kappa}\beta_b)^{-N}}_{\text{leftward}}
 =\left(\frac{\beta_a}{\beta_b}\right)^N,\qquad a\le W<b .
\]
We cancel $\ee^{-\kappa}$ before taking the $N$th power. Since $|\beta_a|\le|\beta_b|$, the remaining factor has modulus at most one.

With all 14 waves retained ($r=W$), Eq.~\eqref{sm:eq:truncated} is exact.
Starting from different GBZ energies, we use Newton's method to find 40 distinct energies $E_{\rm SW}$ at which the round-trip matrix has an eigenvalue of one.
For each level, we refine the corresponding root of the $\kappa=0$ boundary determinant in 50-digit arithmetic to obtain $E_{\rm ref}$.
Figure~\ref{sm:fig:accuracy}(b) shows the maximum of $|E_{\rm SW}-E_{\rm ref}|$ over these 40 levels at each $N$.
The largest error across all 34 lengths is $3.79\times10^{-14}$ at $N=65$. At $N=10^6$, the maximum is $5.73\times10^{-16}$.

\begin{figure}[htbp]
 \centering
 \includegraphics[width=166mm]{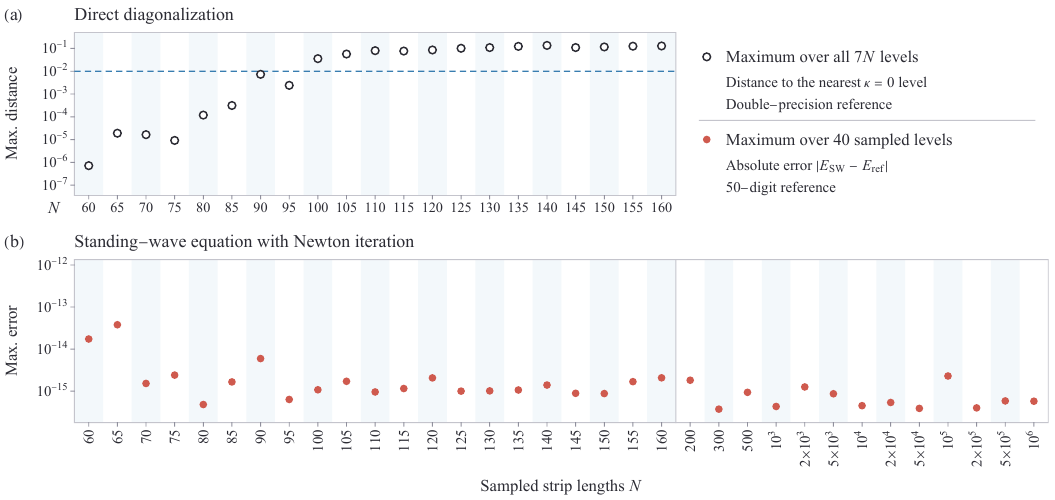}
 \caption{\label{sm:fig:accuracy}Numerical stability for $W=7$ and $\kappa=0.3$. Each point represents one sampled length $N$.
 (a) Maximum distance to the nearest $\kappa=0$ level over all $7N$ eigenvalues at $N=60,65,\ldots,160$. The dashed line marks $10^{-2}$.
 (b) Maximum absolute error over 40 levels at the same 21 lengths and 13 additional lengths up to $10^6$.}
\end{figure}
\par\endgroup

\end{document}